\RequirePackage{fix-cm}
\documentclass[fleqn,usenatbib]{mnras}

\usepackage{newtxtext,newtxmath}

\usepackage[T1]{fontenc}
\usepackage{amsmath}
\usepackage{multirow}
\usepackage{bm}
\usepackage{booktabs}
\usepackage[para]{threeparttable}
\usepackage[justification=centering]{caption}

\DeclareRobustCommand{\VAN}[3]{#2}
\let\VANthebibliography\thebibliography
\def\thebibliography{\DeclareRobustCommand{\VAN}[3]{##3}\VANthebibliography}

\usepackage{graphicx}	
\usepackage{amsmath}	
\usepackage{threeparttable}
\usepackage{booktabs}
\usepackage{bm}

\title[Heating and Chemistry]{Atmospheric Thermal Structure and Chemistry of the Auroral Ultracool Dwarf LSR J1835+3259 I: Extreme-State Retrievals with JWST/NIRISS-SOSS}

\author[Fei Wang et al.]{
Fei Wang,$^{1}$\thanks{f.wang5@herts.ac.uk}
Ben Burningham,$^{1}$
Stuart Littlefair,$^{2}$
Eleanor Pike,$^{2}$
J. Sebastian Pineda $^{3}$
\\
$^{1}$Department of Physics, Astronomy and Mathematics, University of Hertfordshire, AL10 9AB, Hatfield, UK\\
$^{2}$Astrophysics Research Cluster, School of Mathematical and Physical Sciences, University of Sheffield, Sheffield, S3 7RH, UK\\
$^{3}$Laboratory for Atmospheric and Space Physics, 3665 Discovery Drive Boulder, CO 80303, USA}

\date{Accepted XXX. Received YYY; in original form ZZZ}

\pubyear{\the\year{}}

\begin{document}
\label{firstpage}
\pagerange{\pageref{firstpage}--\pageref{lastpage}}
\maketitle

\begin{abstract}
Auroral processes have been proposed to drive optical and infrared variability in ultracool dwarfs through atmospheric heating and potentially enhanced $\mathrm{H}^{-}$ abundances. To investigate this hypothesis, we performed atmospheric retrievals on spectra corresponding to the maximum and minimum brightness near 1~$\mu$m of the auroral ultracool dwarf LSR~J1835+3259, selected from JWST/NIRISS-SOSS time-series observations. The retrievals favour an upper atmosphere approximately 300~K warmer than predicted by radiative--convective equilibrium models, but provide no statistical preference for a non-thermal enhancement of $\mathrm{H}^{-}$. Models adopting thermal-equilibrium $\mathrm{H}^{-}$ abundances reproduce the spectra well, with volume mixing ratios reaching approximately $10^{-12}$ at $10^{-3}$~bar and contributing appreciably to the continuum opacity in the upper atmosphere. Auroral electron-beam heating may contribute to the inferred warming. However, the beam power may fall short of that required to sustain the retrieved thermal structure, suggesting a possible role for additional heating or atmospheric energy transport. Comparison of the two states suggests possible contributions to the observed variability from small differences in upper-atmospheric temperature, cloud structure, while no statistically significant differences in retrieved gas abundances. These results illustrate both the potential and the limitations of extreme-state retrievals for probing subtle atmospheric variability. A full time-series retrieval is needed to constrain the temporal relationships among atmospheric components and further assess their possible connection to auroral processes.
\end{abstract}




\section{Introduction}

Ultracool dwarfs (UCDs) are substellar objects with spectral types later than M7V, covering a temperature range from approximately 2700 K, corresponding to the end of the stellar main sequence, down to around 200 K, which includes the latest known Y dwarfs. Their atmospheric diversity is primarily governed by effective temperature ($T_{\rm eff}$), surface gravity, and metallicity, parameters that span a wide range overlapping with both cool stars and giant exoplanets. An important process influencing objects across this whole UCD sequence is the formation of clouds, which have a substantial impact on atmospheric chemistry and its long-term evolution \citep{allard1997model,lodders2002atmospheric,helling2008comparison}. UCDs with the coolest spectral types are often considered scaled-up analogs of exoplanets. They provide valuable observational laboratories for studying many of the same atmospheric processes that govern the formation and composition of giant planets, but without the stellar contamination and prohibitively low signal-to-noise(S/N).

UCDs are fully convective and do not possess the shear boundary that separates convective and radiative layers in more massive stars \citep{chabrier1997structure}. Nevertheless, they are capable of generating magnetic fields through dynamo mechanisms similar to those observed in earlier-type stars \citep{linsky1980stellar}. The presence and dissipation of magnetic fields in UCDs can be inferred through various activity indicators, including $\rm H_{\alpha}$ emission, X-ray flux, and radio signals \citep{pineda2017panchromatic}. The overall detection rate of radio emission in unbiased samples of UCDs is approximately 7\% to 10\% \citep{lynch2016radio,route2016second,kao2024occurrence}. Notably, the nature of the radio emission detected from UCDs is distinct from that typically seen in low-mass stars. In stars, quiescent radio emission is usually attributed to a slowly varying gyrosynchrotron component observed at gigahertz frequencies. In contrast, UCDs often exhibit short-duration, intense radio bursts superimposed on a weaker quiescent background \citep{route2012arecibo,burgasser2015radio,kao2016auroral,rose2023periodic,yiu2025unusual,wandia2026radio}. Observations of individual UCDs, with spectral types ranging from M8.5 to T6.5, have revealed that these bursts are often periodic, highly circularly polarized, and possess high brightness temperatures \citep{hallinan2008confirmation,berger2009periodic,williams2015rotation}. These properties are inconsistent with the gyrosynchrotron emission typically observed in low-mass stars and instead are well explained by the electron cyclotron maser instability (ECMI) \citep{treumann2006electron}. ECMI requires energetic electron beams propagating along magnetic field lines, analogous to the auroral current systems that generate radio emission in the Solar System's giant planets \citep{saur2004plasma,cowley2001origin}. The presence of these electron beams provides a natural mechanism for depositing energy into UCD atmospheres, potentially modifying their thermal structure, ionization state, and chemistry.


Aurorae are the result of energy dissipation from stable, large-scale magnetospheric current systems \citep{sinclair2017jupiter,sinclair2018jupiter,rodriguez2024temperature} and are commonly observed in radio-emitting ultracool dwarfs \citep{pineda2017panchromatic,hallinan2015magnetospherically,faherty2024methane,nasedkin2025jwst}. By analogy with the gas giants, magnetospheric current systems in auroral UCDs can drive the precipitation of energetic electrons along magnetic field lines into the atmosphere \citep{hallinan2015magnetospherically}.
In the case of the solar system planets, such electron precipitation produces highly polarized radio emission at kilohertz to megahertz frequencies. Observations of solar system analogs suggest that in addition to
this radio emission we should expect observable ultraviolet
(UV) and infrared (IR), as well as $\rm H_{\alpha}$, emission
from the interaction of these auroral electrons with the
brown dwarf atmosphere \citep{badman2015auroral}. One signature of auroral phenomenon in the solar system is the
collisional ionization of molecular hydrogen and production of $\rm H_{3}^{+}$ . Spectral lines from the rotational-vibrational modes of $\rm H_{3}^{+}$  are one
of the strongest signatures of aurora from the Jovian ionosphere \citep{maillard2011molecular}. The precipitating electrons could significantly increasing the density of negative hydrogen ions \citep{hallinan2015magnetospherically}. Besides these auroral chemistry tracers, large scale currents generated by electrons flowing along magnetic field lines could interact with the atmosphere, depositing energy into the atmosphere, and result in auroral heating. Such interactions may create an perturbing the thermal structure of the atmosphere like in inversions evidenced in polar regions of Jupiter or induce a temperature inversion in the region from which the optical light emerges. This auroral heating mechanism has also been explored in objects like CWISEP J1935-1546 \citep{faherty2024methane} and SIMP J01365663+0933473, which shows evidence of a temperature inversion possibly associated with auroral processes \citep{kao2016auroral,kao2018strongest,morley2014spectral,mccarthy2025jwst,nasedkin2025jwst}.


Auroral heating and auroral-induced chemistry, such as changes involving $\mathrm{H}_\alpha$ and $\mathrm{H}^{-}$, may further modulate the observed variability in ultracool dwarfs. These processes likely act alongside other mechanisms, including inhomogeneous cloud coverage \citep{radigan2014independent} and localized thermal hotspots \citep{robinson2014temperature}.  All radio-emitting UCDs detected to date have shown some form of photometric variability \citep{harding2013periodic}, often correlated with the rotation period of the object. In several cases, these variations exhibit coherent and stable light curves over extended timescales, suggesting the presence of persistent magnetic features or auroral ovals on the surface. 

One prominent example is LSR~J1835+3259, an auroral M8.5 dwarf located at a distance of 5.67 parsecs. With a bolometric luminosity approximately $10^{-3.4}$ times that of the Sun, it lies at the boundary between stars and brown dwarfs. This object is a rapid rotator, with a rotation period of just 2.84 hours. Using time-resolved spectrophotometry from the Keck Observatory, \citet{hallinan2015magnetospherically} detected simultaneous variability in both radio and optical auroral emissions from LSR~J1835+3259. These emissions were attributed to magnetospheric currents associated with the auroral process.  The physical mechanism responsible for optical-infrared variability in auroral UCDs remains an open question. In the case of LSR~J1835+3259, \citet{hallinan2015magnetospherically} proposed that optical variability, particularly in the $\mathrm{H}_\alpha$ feature at 656.3 nm, is modulated by the object's rotation. The variability was consistent with a surface feature resembling a blackbody emitter. One proposed explanation involves auroral electrons impacting the photosphere, liberating free electrons and significantly increasing the density of negative hydrogen ions. This change in ion density may alter the local continuum opacity, producing the observed variability. Alternatively, the variability could be due to localized heating from the electrons.


Distinguishing between different variability origins requires precise observational techniques. Time-resolved spectroscopy provides the most powerful constraints on the underlying variability mechanisms as the amplitude of variability at each wavelength can test emission mechanisms. Furthermore, time-resolved spectroscopic monitoring probes the top-of-atmosphere (TOA) structure as a function of both rotational phase and wavelength. This technique enables the reconstruction of a three-dimensional view of the atmosphere and helps disentangle the physical processes responsible for variability across a range of pressure levels (e.g., \citealp{morley2014spectral,biller2024jwst,mccarthy2025jwst}).


As a follow-up to previous study \citep{hallinan2015magnetospherically}, we obtained JWST/NIRISS-SOSS time-series spectroscopy of LSR~J1835+3259, spanning 0.85–2.8 $\rm \mu m$  across a full rotational period (see \citealt{pike2026jwst} for details of the data reduction). Using perturbations to the PICASO grid models, \citet{pike2026jwst} demonstrated that the observed spectral variability can be explained by a combination of localized atmospheric heating and non-equilibrium chemistry. In this paper, we investigate the atmospheric origin of the variability through atmospheric retrievals of the same time-series dataset, with the primary goal of identifying signatures of auroral heating and aurora-induced chemistry.

In this first paper of the series, we focus on two representative spectra corresponding to the extrema of spectra brightness. We perform atmospheric retrievals on both spectra to investigate differences in their thermal structures, chemical abundances, and cloud properties. By comparing these two atmospheric states, we identify the dominant physical processes responsible for the observed spectral variability and provide the retrieval-based constraints on auroral heating and aurora-driven chemistry in LSR~J1835+3259. In the companion paper (Part II), we extend the analysis to the complete time-series dataset using the eigenspectra-based retrieval framework \texttt{Tempawral} \citep{wang2026tempawral}, enabling a phase-resolved investigation of the atmospheric variability across the full rotational cycle.


Section \ref{sec:data} provides an overview of the time-series spectra of LSR~J1835+3259 used in this study. Section \ref{sec:method} outlines the retrieval framework, including two new gas profile parameterizations designed to incorporate the effects of rainout chemistry and additional chemical perturbation. In Section \ref{sec:res}, we present and interpret the retrieved atmospheric properties, including chemical abundances, temperature structure, and cloud characteristics, and also discusses the potential parameter degeneracies and potential link with auroral process.
Section \ref{sec:com} focuses on the differences between the retrieved properties of the Maximum-variability and Minimum-variability spectra, in order to investigate the physical origins of spectral variability.
Finally, Section \ref{sec:sum}  summarizes the key findings of this analysis and discusses prospects for future time-resolved spectral retrieval techniques.

\begin{figure*}
	\includegraphics[width=2.1\columnwidth]{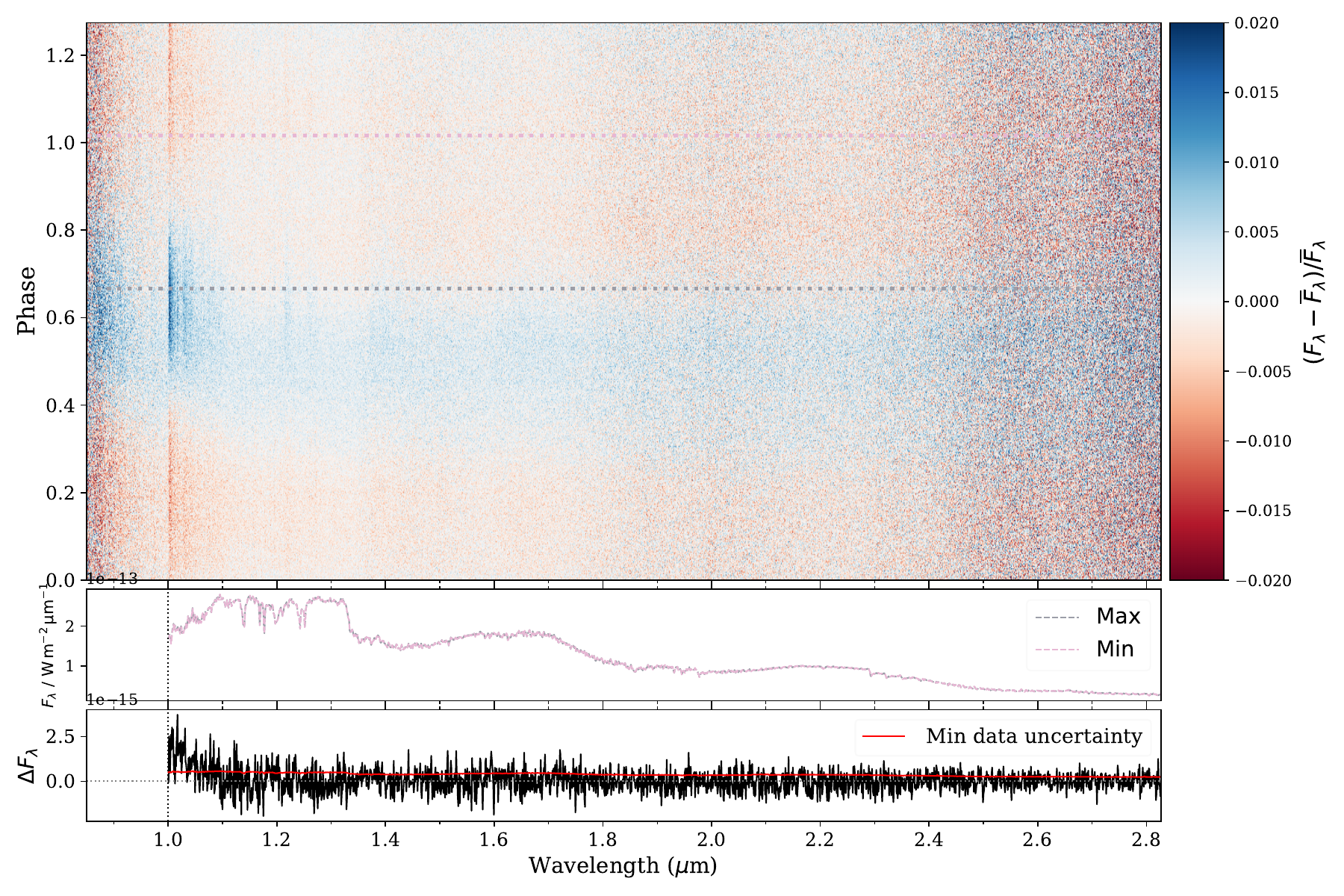}
    \caption{Near-infrared (0.85--2.8~$\mu$m) time-series spectra of LSR~J1835+3259 obtained with JWST/NIRISS-SOSS.
    \textbf{Upper panel.} The 475 spectra are stacked in order of rotational phase. Each spectrum is shown as the fractional deviation from the time-averaged spectrum at each wavelength. The strongest variability occurs near 1~$\mu$m. The spectra with the highest and lowest flux near this wavelength are highlighted in pink and grey, respectively.
    \textbf{Lower panel}. Comparison of the maximum- and minimum-brightness spectra. The uncertainties in the minimum-brightness spectrum are shown for reference.}
    \label{fig1}
\end{figure*}

\section{LSR~J1835+3259 Near-infrared time-series spectra} \label{sec:data}

The time-series near-infrared dataset of LSR~J1835+3259 was obtained as part of the JWST Cycle 1 observing program (Program ID: 1874; PI: Stu Littlefair). Observations were carried out using the Near Infrared Imager and Slitless Spectrograph in Single Object Slitless Spectroscopy mode (NIRISS/SOSS). This mode provides continuous wavelength coverage from 0.85 to 2.8 $\mu m$. The dataset was reduced using STScI \texttt{jwst} calibration pipeline (\textbf{v 1.12.5}). We refer the reader to \citet{pike2026jwst} for details of the data reduction. A total of 475 spectra were obtained, covering approximately 1.2 rotational phases of the target, as shown in Figure \ref{fig1}.

The median signal-to-noise ratio (SNR) across all 475 spectra is 267. To highlight the subtle variability of this object, we calculate the fractional deviation of each spectrum from the time-averaged spectrum, $(F-\langle F\rangle)/\langle F\rangle$. This quantity represents wavelength-resolved deviations from the mean, rather than a peak-to-peak variability amplitude. These deviations reach approximately $\pm3$ per cent at wavelengths slightly longer than $1\,\mu$m. The modulation in this region may reflect contributions from both alkali and FeH absorption. Using the fractional flux deviation near $1\,\mu$m as the selection criterion, we identify the two spectra with the highest and lowest fluxes in this region. These are designated as the Maximum-brightness and Minimum-brightness spectra (hereafter referred to as the \texttt{Max} and \texttt{Min} spectrum, respectively). As shown in the lower panel of Figure \ref{fig1}, even these two extreme cases show only slight differences. The overall spectral shapes are nearly identical, with minor deviations in specific molecular absorption features. For the atmospheric retrievals, we restrict the wavelength range to $\lambda \ge 1.0\,\mu$m because the current models do not adequately reproduce the pressure-broadened wings of the K and Na resonance lines at shorter wavelength \citep{burningham2017retrieval}. We therefore exclude these wavelengths to minimize potential systematic biases in the retrieved atmospheric properties.

\section{Retrieval Framework} \label{sec:method}

\begin{table*}
    \centering
    \renewcommand{\arraystretch}{1.5}

    \begin{threeparttable}
        \caption{Retrieved parameters and priors in the
        \texttt{Max\_H$^{-}$\_met} model}

        \begin{tabular}{lll}
            \toprule
            \textbf{Parameter} & \textbf{Description} & \textbf{Prior} \\
            \midrule

        $\log f_{\rm i}$ & Log of VMR of a uniform gas & $>-12$, $\sum f_i = 1$ \\
        $\log g$ & Logarithm of surface gravity ($g$ in cm\,s$^{-2}$) & $ 0.5 \leq \log g \leq 6$ \\
        $\rm R^2/D^2$ & Radius-to-distance scale factor ($\rm R_J$/pc) & $1 \rm M_{Jup} \leq g R^2 / G \leq 80 M_{Jup}$ \\
        $\rm \Delta \lambda$ & Wavelength shift & -0.01<$\rm \Delta \lambda<0.01 \mu m$ \\
        $\log f$\tnote{a} & Tolerance factor &  $0.01 \times \min (\sigma_i^2), 100 \times \max (\sigma_i)$ \\
         $\rm \gamma$ & Smoothing hyperparameter & Inv. Gamma ($\Gamma(\gamma, \alpha, \beta)$), $\alpha = 1, \beta=10^{-5}$ \\
                
        $\rm T_i$ & Temperature at a given pressure level & $<4000 \ \mathrm{K}$ \\
        
        $\rm f_{cld}$ & Cloud fraction &  $0 < \rm f_{cld} < 1$ \\
        $\rm \tau_{pcs}$ & Cloud total optical depth at 1 $\mu m$ & $0 < \rm \tau_{pcs} < 100 $  \\

        $\rm log\ p_{pcs}$ & Cloud top pressure &  $-4 \leq \log(\mathrm{P_{FeH}}) \leq 2.3 $  \\

        $\rm \Delta log P_{pcs}$ & Cloud thickness &   $\rm log\ p_{pcs} +\rm \Delta P_{pcs} \leq 2.3 $ \\

        $\rm \omega_{pcs}$  & Cloud single scattering albedo &   $0 < \delta < 1$ \\
        
        $\rm \alpha_{pcs}$  & Power index, wavelength-dependent cloud opacity as $\rm \tau_{cloud} \propto \lambda^{\alpha}$  & $-10 <\rm \tau_{cloud}<10$ \\
        log$\rm P_{FeH}$ & Rainout pressure of FeH  &  $-4 \leq \log(\mathrm{P_{FeH}}) \leq 2.3 $ \\
        $\rm \alpha_{FeH}$  &  Gradient of FeH & $-12<\rm \alpha_{FeH} < 0 $ \\
        $\rm log\ p_{ref}^{H^{-}}$  &  Mid point pressure level where  perturbation happens & $-4 \leq \rm log (P_{H^{-}}) \leq 2.3 $ \\

        $\rm \Delta P_{H^{-}}$  &  Pressure range that distribute the perturbation & 
        
        $\rm log\ p_{ref}^{H^{-}}-\frac{\rm \Delta P_{H^{-}}}{2} \geq \log P_{\text {top }}$;  $\rm log\ p_{ref}^{H^{-}} + \frac{\rm \Delta P_{H^{-}}}{2} \leq  \log P_{\text {base }}$
        \\  $\rm H^{-}_{pert}$  & Amplitude of $\rm H^{-}$ abundance change. & $-4 \leq \rm  H^{-}_{pert} \leq 4 $ \\

        $[\mathrm{M/H}]_{\rm bg}$  & Background metallicity & $-1 \leq \rm  \rm M/H \leq 2 $ \\

            \bottomrule
        \end{tabular}

        \begin{tablenotes}[flushleft]
            \footnotesize
            \item[a] $\log f$ denotes the tolerance parameter $b$ in
            $s_i^2=\sigma_i^2+10^b$, which adds a wavelength-independent
            variance term to the observational variance to allow
            for additional model--data scatter.   
        \end{tablenotes}
        \label{tab1}
    \end{threeparttable}
\end{table*}

To investigate the mechanisms underlying the observed variability, we perform atmospheric retrievals on both the \texttt{Max} and \texttt{Min} spectra using the \texttt{Brewster} retrieval framework \citep{burningham2017retrieval,burningham2021cloud}. A detailed description of the framework is provided in \citet{burningham2017retrieval}. Here, we summarize its key features along with the new implementations introduced for this study.

The one-dimensional atmospheric model is divided into 64 layers (corresponding to 65 pressure levels), spanning a pressure range from $10^{-4}$ to $10^{2.4}$ bar, in steps of 0.1 dex. This range was selected to encompass the atmospheric depths probed by the observed spectra and to match the availability of relevant opacity data, and the model spectra do not depend strongly on the choice of pressure bins used. Molecular opacities were drawn from the compilation of \citet{Freedman2008,Freedman2014}.

In this study, we include the following absorbing gases: H$_2$O \citep{polyansky2018exomol}, CO \citep{Goorvitch1994}, TiO \citep{Schwenke1998}, VO \citep{Plez1998}, CrH \citep{Burrows2002}, FeH \citep{Dulick2003,sharp2007atomic}, Na \citep{Allard2007a,Allard2007b}  K \citep{Allard2007a,Allard2007b}, and atomic elements of Ca, Fe, and Al \citep{Ryabchikova2015}. These species have been previously identified as key absorbers in the spectra of M dwarfs \citep{
souto2020stellar,souto2022detailed,hejazi2024high,malcolm2026eso}. We note here the FeH opacity used in this study based on the $F^{4}\Delta-X^{4}\Delta$ line list of \citet{Dulick2003}. The calibration uncertainties discussed in  \citet{gharib2021exoplines} concern the separate $E^{4}\Pi-A^{4}\Pi$ transitions near $1.58\,\mu$m from \citet{hargreaves2010high}, which are not included in our adopted FeH dataset. Consequently, no corresponding correction is applied.

We include Rayleigh scattering by H$_2$ and He, H$^{-}$ bound--free and free--free absorption \citep{john1988continuous,bell1987free}, and H$_2^{-}$ free--free absorption \citep{bell1980free}. We also include collision-induced absorption by H$_2$--H$_2$ \citep{richard2012new} and H$_2$--He \citep{saumon2012new} pairs. At temperatures above approximately 2000 K, H$^{-}$ absorption can become an important source of continuum opacity \citep{shulyak2020stellar,lothringer2018extremely}, depending on the electron abundance and atmospheric conditions. H$^{-}$ bound-free absorption has a distinctive wavelength dependence, with a long-wavelength cutoff at approximately $1.64\,\mu{\rm m}$ (Figure \ref{fig3}, bottom panel).

The abundances of atomic H, free electrons, and $\mathrm{H}^{-}$ are interpolated from the \texttt{Brewster} thermochemical equilibrium grid using the retrieved P--T profile, background metallicity ($[\mathrm{M/H}]_{\rm bg}$), and C/O ratio. The grid was calculated using the NASA Chemical Equilibrium with Applications (CEA) Gibbs free-energy minimization code \citep{mcbride1996computer}, following established thermochemical modelling approaches (e.g. \citealt{visscher2006atmospheric,visscher2010atmospheric,visscher2012chemical,moses2013compositional}). It spans pressures of $10^{-6}$--300~bar, temperatures of 300--4000~K, metallicity of $-1.0 < [\mathrm{M/H}] < +2.0$, and C/O ratios of 0.25--2.5 times the solar value.

Opacities were down-sampled to a fixed resolving power of $R = 10,000$ from high-resolution cross-sections calculated at a resolution of 0.01 cm$^{-1}$. The forward models were calculated at $R = 10,000$ which was then convolved to match the data. 
For comparison with the observations, we convolve the model spectra with a Gaussian approximation to the instrumental line-spread function at a constant resolving power of $R=700$. The corresponding FWHM varies with wavelength as $\Delta\lambda=\lambda/700$. The convolved spectra are evaluated at the observed wavelengths. We adopt a Gaussian likelihood assuming independent errors. We retrieve a tolerance parameter $\log f$ which denotes $b$ in $s_i^2=\sigma_i^2+10^b$, where $\sigma_i$ is the observational uncertainty. This term allows for underestimated observational uncertainties and additional model--data scatter.

\begin{figure*}
	\includegraphics[width=1.8\columnwidth]{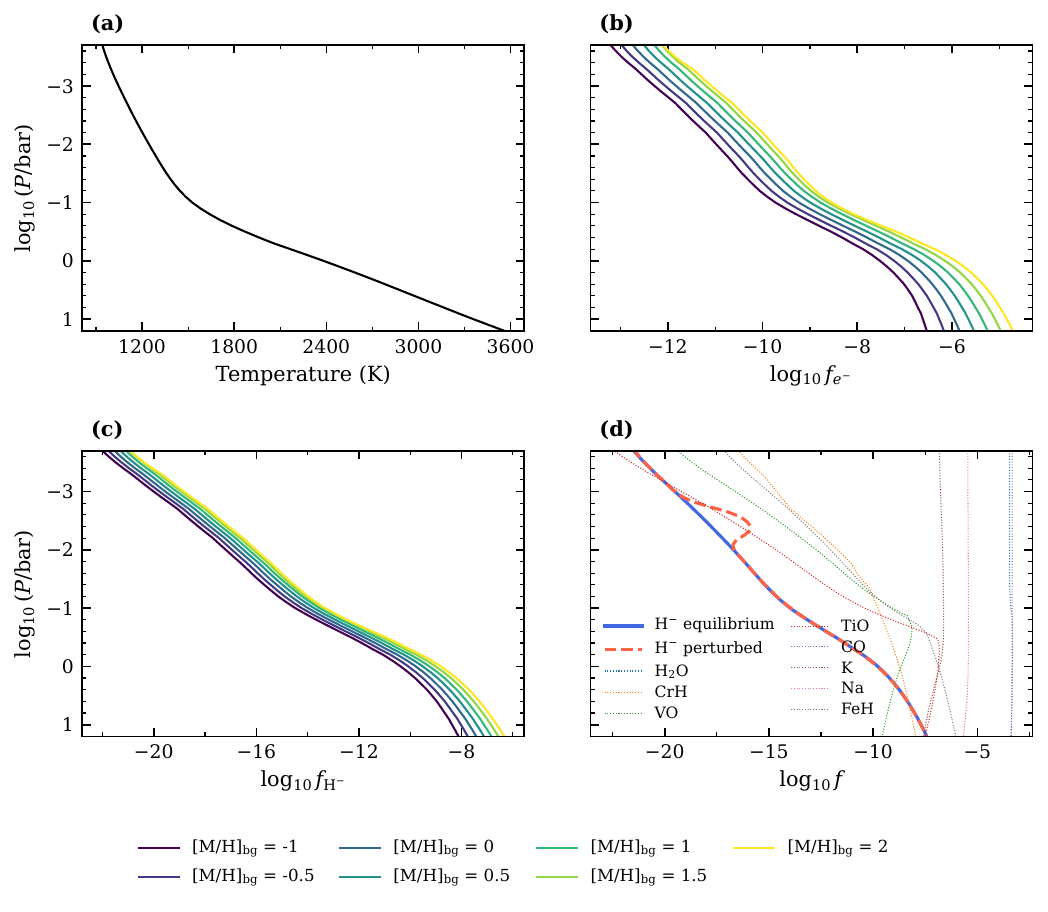}
    \caption{Equilibrium chemistry and an illustrative $\mathrm{H}^{-}$ abundance perturbation for a Sonora thermal profile with $T_{\rm eff}=2400\,{\rm K}$ and $\log g=5.0$ (cgs). (a) Adopted temperature--pressure profile. (b,c) Equilibrium electron and $\mathrm{H}^{-}$ volume mixing ratios from the \texttt{Brewster} chemistry grid for metallicity ranging from $[{\rm M/H}]=-1$ to $+2$, with the thermal profile and C/O ratio held fixed. (d) Illustration of the $\mathrm{H}^{-}$ abundance perturbation parameterization (red dashed curve). A 2~dex enhancement is applied over a 0.5~dex interval in log pressure centred at $\log_{10}(P/{\rm bar})=-2.5$, followed by Gaussian smoothing with a standard deviation of two native atmospheric layers.}
    \label{fig2}
\end{figure*}

\subsection{Non-uniform with Altitude Gas Parameterization}

The uniform-with-altitude parameterization is commonly used to represent molecular abundances in atmospheric retrievals. While effective for capturing broad opacity trends, this approach has notable limitations. It may result in nonphysical abundance estimates and fails to capture altitude-dependent variations that can arise due to rainout chemistry, or aurora-induced processes. These effects can significantly alter the vertical gas distribution, especially for species with strong pressure-dependent opacities. In this study we implement two new parameterizations for non-uniform species.

\subsubsection{Rainout Gas Parameterization}

FeH is a key rainout-sensitive species in M dwarf atmospheres. Its abundance profile varies substantially with altitude due to condensation processes. Panel (d) in Figure \ref{fig2} shows the predicted vertical FeH profile from the Sonora thermochemical grid model at $T_{\rm eff} = 2400\,\rm K$ and $\log g = 5.0$. The FeH abundance shows a clear depletion with shallower pressure. There have been attempts to introduce non-uniform gas parameterizations into atmospheric retrievals. For example, \citet{changeat2019toward} and \citet{bourrier2020optical} employed multi-parameter approaches requiring four or five free parameters to model vertical abundance profiles. \citet{rowland2023toward} explored a simpler two-step function to recover FeH rainout signatures. In this study, we implement a flexible and physically motivated three-parameter gradient model to describe the FeH abundance profile. This profile is characterized by:
1. The mixing ratio at the turning point, $\log f_{\rm FeH}$; 2. The slope of the decrease in abundance with pressure, $\rm \alpha_{FeH}$; 3. The pressure level at which the transition begins, $\rm  log\ P_{FeH}$. Deeper than $\rm log\ P_{FeH}$, the mixing ratio is held constant. This parameterization is similar to the approach described in \citet{kuhnle2025water} and allows us to better constrain both the rainout location and the abundance gradient. We also tested a uniform FeH profile for comparison, this approach resulted in strong degeneracy with the temperature profile and introduced artificial oscillations (“wiggles”) in the retrieved PT structure. These artifacts further justify the use of a non-uniform parameterization for rainout-affected species.

\subsubsection{$\rm H^{-}$ Profile Parameterization}

H$^{-}$ is an important source of continuum opacity in high-temperature atmospheres, including the solar photosphere and the atmospheres of ultra-hot Jupiters at temperatures $\gtrsim2500\,{\rm K}$ \citep{john1988continuous,lothringer2018extremely}. Under these conditions, thermal ionization of metals supplies free electrons that support H$^{-}$ formation. Its contribution depends on the local temperature, pressure, and chemical composition. In cooler atmospheres, reduced thermal ionization limits the availability of free electrons and weakens H$^{-}$ population.

This temperature dependence also influences the vertical distribution of H$^{-}$. Figure \ref{fig2} shows the predicted H$^{-}$ mixing-ratio profile in a cloud-free, solar-composition atmosphere from the Sonora-Bobcat grid, with $T_{\rm eff}=2400\,{\rm K}$ and $\log g=5.0$ \citep{marley2021sonora}. In this model, the H$^{-}$ mixing ratio decreases from approximately $10^{-10}$ at 1 bar to below $10^{-20}$ at 1 mbar as the atmosphere becomes cooler and less dense towards lower pressures. Additional atmospheric heating could modify this equilibrium profile by changing the local temperature and degree of thermal ionization. Processes such as auroral heating \citep{hallinan2015magnetospherically}, acoustic-wave dissipation \citep{narain1996chromospheric} and magnetic reconnection \citep{klimchuk2006solving} can heat the outer atmospheres of low-mass stars and produce temperature inversions \citep{mamonova2026young}. Our retrieval accommodates the equilibrium chemical response to such heating by calculating the H$^{-}$ abundance using the retrieved P–T profile, without specifying the heating mechanism.

The equilibrium H$^{-}$ profile also depends on the background metallicity ($[\rm M/H]_{bg}$). Panels b and c of Figure \ref{fig2} show the equilibrium electron and H$^{-}$ volume mixing ratios from the \texttt{Brewster} chemistry grid for $-1 \leq [{\rm M/H}] \leq +2$. Higher metallicities generally yield larger electron abundances, favouring H$^{-}$ formation. We therefore treat the metallicity used to calculate this profile as a free parameter, allowing the equilibrium H$^{-}$ abundance to respond to both the atmospheric thermal structure and the availability of electron donors.

In addition to these thermal effects, non-thermal processes may alter the H$^{-}$ abundance through ionization beyond that predicted by local chemical equilibrium. In particular, LSR~J1835+3259 is a confirmed auroral ultracool dwarf, and auroral particle precipitation may supply additional free electrons through collisional ionization, potentially enhancing H$^{-}$ formation. Such effects are not captured by interpolating equilibrium abundances at the retrieved temperature and pressure, motivating the perturbed H$^{-}$ profile described below. We introduce a perturbed abundance profile with three additional free parameters: the reference pressure at which the abundance begins to depart from equilibrium, $\log p_{\rm ref}^{\rm H^{-}}$; the perturbation amplitude, ${\rm H^{-}_{pert}}$; and the pressure interval over which the perturbation is distributed, $\Delta P_{\rm H^{-}}$. At pressures greater than $p_{\rm ref}^{\rm H^{-}}$, the H$^{-}$ abundance follows the equilibrium profile. At lower pressures, it transitions towards an perturbed profile, with the magnitude and pressure extent of the perturbation controlled by ${\rm H^{-}_{pert}}$ and $\Delta P_{\rm H^{-}}$, respectively. This parameterization allows us to explore departures from equilibrium that could be associated with auroral electron precipitation, without assuming a specific physical origin.

Our retrieval framework thus adopts a non-uniform rainout-gradient parameterization for FeH, a perturbed profile for H$^{-}$, and vertically uniform volume volume mixing ratios for all other gases.

\begin{table*}
    \centering
    \caption{Comparison of Nine Retrieval Configurations}
    \label{tab:retrieval_comparison}
    \begin{tabular*}{\textwidth}{@{\extracolsep{\fill}}clllrrrrrr@{}}
        \toprule  
        \toprule  
        & & & & \multicolumn{3}{c}{``free'' profile}
                & \multicolumn{3}{c}{``hybrid'' profile} \\
        \cmidrule(lr){5-7} \cmidrule(lr){8-10}
        Configuration & Background metallicity & Clouds
        & H$^{-}$ perturbation
        & $k$ & $\chi^2_{\mathrm{red,no\,tol}}$ & $\Delta\mathrm{BIC}$
        & $k$ & $\chi^2_{\mathrm{red,no\,tol}}$ & $\Delta\mathrm{BIC}$ \\
        \midrule
        1 & Free & Cloudy & None
          & 37 & 243.41 & \textbf{0.00}
          & 30 & 211.11 & \textbf{0.00} \\
        2 & Free & Cloudy & Signed
          & 40 & 243.45 & 13.76
          & 33 & 223.83 & 22.36 \\
        3 & Free & Cloudy & Enhancement only
          & 40 & 249.82 & 27.46
          & 33 & 234.57 & 29.12 \\
        \midrule
        4 & Fixed solar & Cloudy & None
          & 36 & 364.83 & 205.26
          & 29 & 316.78 & 212.52 \\
        5 & Fixed solar & Cloudy & Signed
          & 39 & 285.76 & 185.17
          & 32 & 272.15 & 178.54 \\
        6 & Fixed solar & Cloudy & Enhancement only
          & 39 & 309.82 & 242.61
          & 32 & 310.06 & 233.24 \\
        \midrule
        7 & Free & Al$_2$O$_3$ & Signed
          & 40 & 334.40 & 426.98
          & \multicolumn{1}{c}{---}
          & \multicolumn{1}{c}{---}
          & \multicolumn{1}{c}{---} \\
       \midrule
        8 & Free & Clear & None
          & 31 & 407.09 & 558.66
          & \multicolumn{1}{c}{---}
          & \multicolumn{1}{c}{---}
          & \multicolumn{1}{c}{---} \\
        9 & Fixed solar & Clear & None
          & 30 & 467.78 & 564.76
          & 23 & 481.30 & 668.43 \\
        \bottomrule
    \end{tabular*}
    \begin{tablenotes}
    Note: Reduced $\chi^2$ values use the quoted observational errors without
    fitted tolerance variance, evaluated at the highest-likelihood
    retained samples.
    Sample-based $\Delta\mathrm{BIC}$ values retain that likelihood and
    are referenced to the best configuration within each PT family.
    Here $k$ counts the parameters used in BIC, including fitted tolerance
    parameters but excluding the ``free'' smoothing hyperparameter $\gamma$.
    Background metallicity refers to the H$^{-}$ equilibrium grid.
    \end{tablenotes}
    \label{tab2}
\end{table*}

\subsection{Pressure–Temperature Profile Parameterization}

The pressure–temperature (P–T) profile describes the atmospheric thermal structure and is a key component of spectral interpretation. We adopt two parameterization schemes, referred to as the ``free'' and ``hybrid'' profiles, to assess the sensitivity of our retrieval results to the assumed thermal parameterization.

The ``free'' profile uses a smoothed 13-knot spline, following \citet{line2015uniform}. The temperature knots ($T_i$) are evenly spaced in log pressure across the modeled range of $10^{-4}$ to $10^{2.4}$ bar. This flexible representation accommodates a range of thermal structures, including inversions and nearly isothermal regions, and allows us to explore degeneracies between temperature, chemical abundances, and cloud properties. To discourage overfitting and excessive oscillations, we impose a smoothing prior that penalizes curvature through the second derivative of the profile. The associated hyperparameters, $\alpha$ and $\gamma$, regulate the degree of smoothing. Although this approach permits complex vertical structures, the extent to which these can be constrained depends on the pressure range probed by the observations.

The ``hybrid'' P--T profile follows the prescription of \citet{molliere2020retrieving}, dividing the atmosphere into three regions: an upper atmosphere, a radiative photosphere, and a deeper convective region. The upper atmosphere extends from $P=10^{-4}$~bar to $\tau=0.1$, where $\tau$ is a parameterized optical-depth coordinate defined by $\tau=\delta P^{\alpha}$. Thus, the pressure corresponding to $\tau=0.1$ is determined by the free parameters $\alpha$ and $\delta$, rather than by the wavelength-dependent opacities used in the spectral calculation. Three free temperature parameters, $T_1$, $T_2$, and $T_3$, describe the upper-atmospheric thermal structure and connect it to the photospheric profile. The radiative photosphere follows the Eddington approximation, with its temperature scale set by the free parameter $T_{\rm int}$, while the deeper atmosphere follows a convective adiabat. This parameterization therefore has six free parameters ($T_1$, $T_2$, $T_3$, $T_{\rm int}$, $\alpha$, and $\delta$), allowing flexibility in the upper atmosphere while imposing a more physically prescribed thermal structure at deeper pressures.

\subsection{Clear/Cloudy Model}

We first consider a cloud-free atmosphere, motivated by the relatively high effective temperature of LSR~J1835+3259. However, the recent analysis of 32 mid- to late-type M dwarfs by \citet{iyer2026sphinx} indicates that cloud or dust opacity remains necessary for objects with effective temperatures below approximately 2900~K, including those comparable to LSR~J1835+3259. We therefore also consider a patchy power-law cloud model to explore the role of clouds and the atmospheric heterogeneity suggested by the observed variability.

\texttt{Brewster} models atmospheric heterogeneity by combining multiple independent atmospheric columns, referred to as patches. Radiative transfer is computed separately for each patch, and the total emergent spectrum is obtained by linearly combining the contributions from all patches, weighted by their respective fractional coverage. Importantly, the P-T  profile and gas abundances are assumed to be identical across all patches; only the cloud properties differ between them. In this work, we adopt a two-patch configuration with one patch contains a power-law slab cloud, the other patch is assumed to be cloud-free. The slab cloud is defined by the following parameters: cloud top pressure ($\rm log \ P_{\text{pcs}}$), vertical extent in log-pressure space ($\rm \Delta \log P_{pcs}$), and total optical depth at 1 $\rm \mu m$ ($\rm \tau_{pcs}$). The optical depth of the slab cloud is distributed through its extent as $\rm \mathrm{d} \tau / \mathrm{d} P \propto P$ (looking down), reaching its total value at the high-pressure extent of the slab. This cloud optical depth is wavelength-dependent with a power-index of $\rm \alpha_{pcs}$, while the model allows for a wide range of cloud opacities, we restrict the prior for total optical depth to $ \rm 0.0 \leq \tau_{cloud} \leq 100.0$ at 1 $\rm \mu m$.
This approach provides the flexibility to capture spatially variable cloud structures, such as localized condensate clouds which may contribute to the observed spectral time variability.

\subsection{Parameter Inference}

We perform parameter estimation and model comparison within a Bayesian framework, using the \texttt{emcee} affine-invariant Markov chain Monte Carlo (MCMC) sampler \citep{foreman2013emcee} to sample the posterior distributions of the model parameters. Each retrieval was run for 30,000 iterations with 16 walkers per free parameter. Although a common run length was adopted across configurations, sampling efficiency can vary with model complexity. Full convergence has not been established for all runs, and the reported posterior constraints and model comparisons remain subject to this limitation.

We adopt a combination of uniform and log-uniform priors that broadly encompass the physically plausible range for each parameter. The full list of retrieved parameters, along with their associated priors, is provided in Table \ref{tab1}. A key parameter in our retrieval is the background metallicity ($[\rm M/H]_{bg}$), which we treat as a free parameter. This choice is motivated by the fact that metallicity is strongly correlated with the $\rm H^{-}$  abundance, which is interpolated from precomputed chemical equilibrium grids. Specifically, higher metallicity increase the number of free electrons in the atmosphere (for a given temperature structure), thereby enhancing the $\rm H^{-}$ population. Conversely, lower metallicity reduce the electron supply and suppress the $\rm H^{-}$ opacity. 
For this reason, in some cases we retrieve $[\rm M/H]_{bg}$ simultaneously with other atmospheric parameters, rather than leaving it hard-coded to solar metallicity. This $[\rm M/H]_{bg}$ is only relevant for  the abundances of H, H-, e- etc (i.e. those constituents involved in ionised continuum opacities), and not for the rest of the gas abundances.

The gas-derived metallicity ($[\rm M/H]_{gas}$) is post-computed by considering the elemental composition inferred from the retrieved abundances of absorbing gases and comparing them to their corresponding solar values \citep{asplund2009chemical}. Similarly, the carbon-to-oxygen (C/O) ratio is computed from the retrieved molecular abundances, and is approximated as:

\begin{equation}
\frac{\mathrm{C}}{\mathrm{O}} \approx \frac{\mathrm{CO}}{\mathrm{H}_{2}\mathrm{O} + \mathrm{CO} + \mathrm{VO} + \mathrm{TiO}},
\end{equation}

where CO contributes to both carbon and oxygen budgets, while $\rm H_{2}O$, VO, and TiO primarily contain oxygen. This formulation allows us to infer the C/O ratio and further constrain the chemical composition of the atmosphere.

\begin{figure*}
	\includegraphics[width=2.1\columnwidth]{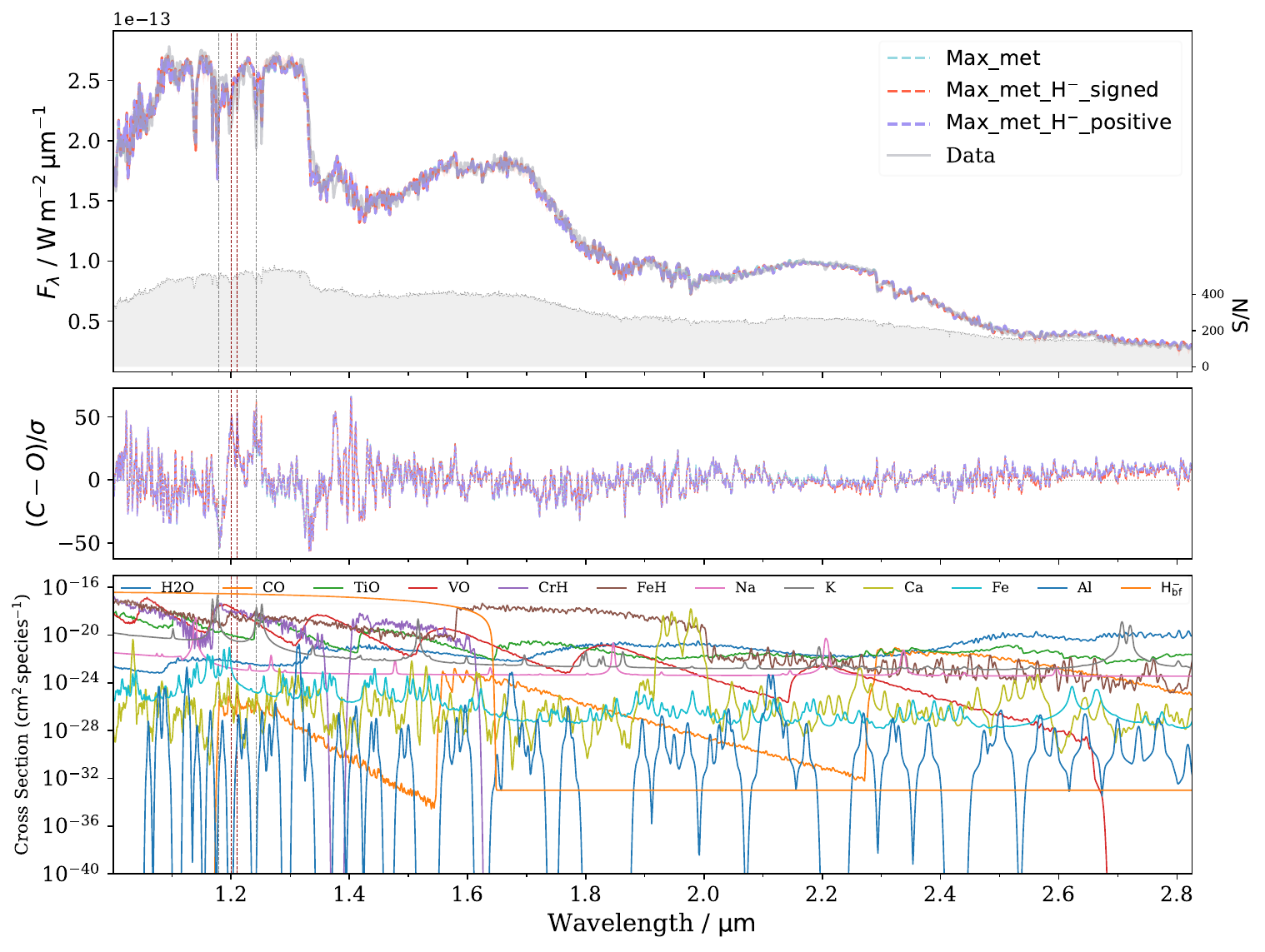}
    \caption{\textbf{Top panel}: Retrieved median spectra from the three highest-ranked retrieval models (\texttt{Max}, \texttt{Max\_H$^{-}$}, and \texttt{Max\_H$^{-}$\_met}) for LSR~J1835+3259, overlaid on the observed spectrum (black). The signal-to-noise ratio (S/N) of the observations is also shown, illustrating the improved data quality at longer wavelengths. \textbf{Middle panel:} Residuals between the retrieved median spectra and the observations, normalized by the observational uncertainties ($\rm \frac{C-O}{\sigma}$). The \texttt{Max\_H$^{-}$\_met} model provides the best fit, yielding the lowest $\Delta$BIC and the smallest residuals, particularly at longer wavelengths. \textbf{Lower panel}: Absorption cross-sections of the opacity source included in the retrieval model over the wavelength range considered.}
    \label{fig3}
\end{figure*}

\subsection{Model Selection}

\subsubsection{Forward Model Spectral Sensitivity to H$^{-}$, Alkali, and Cloud Parameters}

To investigate potential degeneracies between H$^{-}$ absorption,
alkali absorption, and cloud opacity, we performed forward-model
sensitivity tests while keeping the P-T profile
and other atmospheric parameters fixed. We varied the amplitude,
pressure location, and pressure width of the H$^{-}$ abundance
perturbation, the Na and K abundances, and the individual cloud
parameters. Spectral changes were calculated relative to a 
reference model with zero H$^{-}$ abundance enhancement.

The resulting spectra exhibit different wavelength-dependent
responses (see Figure~\ref{fig:hminus_alkali_sensitivity} and Figure~\ref{fig:cloud_sensitivity}). Changes in the H$^{-}$ enhancement produce a broad response with a pronounced transition near the bound-free
threshold at approximately $1.64\,\mu$m. In contrast, the Na and K
abundance variations primarily affect discrete features at the
short-wavelength end of the spectrum. Cloud variations produce
broader changes in the continuum level and spectral shape,
with the wavelength dependence varying among cloud parameters. These differences suggest that the spectral shape can help
distinguish enhanced H$^{-}$ bound-free absorption from alkali
and cloud effects within the adopted model. However, these
fixed-atmosphere sensitivity tests do not quantify degeneracies
when parameters are allowed to vary simultaneously.

\subsubsection{Retrieval Model Configurations}

We performed retrievals using a series of increasingly complex model configurations. These ranged from a cloud-free atmosphere with vertically uniform gas abundances to models incorporating FeH rainout, a free metallicity for the equilibrium H$^{-}$ profile, H$^{-}$ abundance perturbations, and patchy clouds. The cloud-free model was excluded from further analysis because it provided a poor fit to the observed spectra. Table~\ref{tab2} summarizes the principal retrieval configurations explored in this study. Three configurations provided comparably good fits to the \texttt{Max} spectrum:
\begin{enumerate}
    \item \texttt{Max\_met}: a patchy-cloud model with a power-law slab cloud and an equilibrium H$^{-}$ profile interpolated from the chemistry grid using a free metallicity.
    \item \texttt{Max\_met\_H$^{-}$\_signed}: the same configuration, with an additional H$^{-}$ perturbation that allows either enhancement or depletion relative to the equilibrium profile.
    \item \texttt{Max\_met\_H$^{-}$\_positive}: the same perturbed-profile configuration, but with the H$^{-}$ perturbation restricted to enhancements.
\end{enumerate}

We compare the models using the Bayesian Information Criterion (BIC; \citealt{schwarz1978estimating}), which balances goodness of fit against model complexity. Models are ranked in order of increasing $\Delta{\rm BIC}$, defined relative to the model with the lowest BIC. Alternate metrics (BPICs) produce the same results. Table~\ref{tab2} also reports the reduced chi-squared values, calculated using only the observational uncertainties, without the additional variance introduced by the tolerance parameters.

\begin{figure*}
	\includegraphics[width=2\columnwidth]{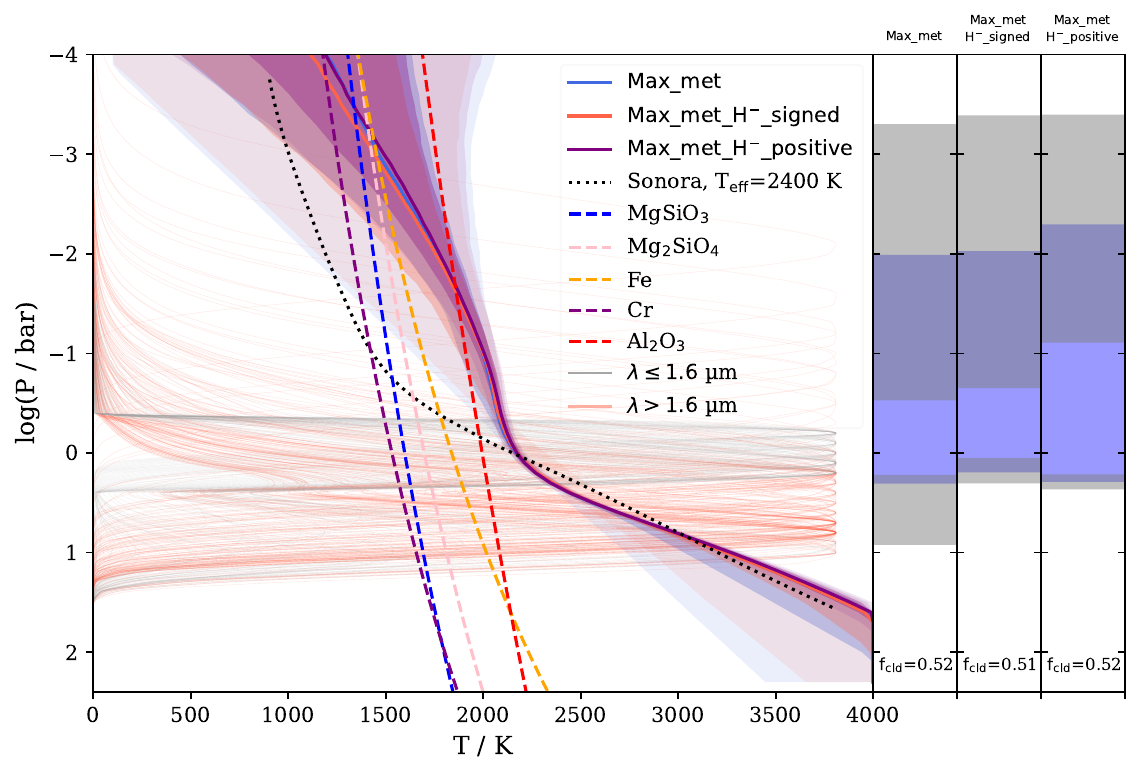}
    \caption{Retrieved P–T profiles (solid lines) and cloud pressures from the 13-knot retrievals for the three leading models: \texttt{Max}, \texttt{Max\_H$^{-}$}, and \texttt{Max\_H$^{-}$\_met}. Shaded regions show the $1\sigma$ and $2\sigma$ credible intervals. Solid coloured lines show self-consistent profiles from the Sonora Diamondback grid, while coloured dashed lines indicate phase-equilibrium condensation curves for candidate condensate species. Bars to the right of each P–T profile indicate the pressure extent of the power-law cloud slab: purple shading marks the median cloud extent, and grey shading shows the $1\sigma$ uncertainty. Normalized contribution functions are shown in grey for $\lambda \leq 1.6\,\mu{\rm m}$ and blue for $\lambda > 1.6\,\mu{\rm m}$, approximately separating the wavelength regions below and above the H$^{-}$ bound-free cutoff. Longer wavelengths generally probe higher, cooler atmospheric layers. The few contribution functions with appreciable contributions at pressures below $10^{-2}$ bar arise primarily from wavelengths longer than $1.6\,\mu{\rm m}$.}
    \label{fig_PT1_top3_pt}
\end{figure*}

\section{Results and Discussions} \label{sec:res}

In this section, we present the results of the atmospheric retrieval analyses. Some atmospheric properties, such as surface gravity, thermal structure, and molecular abundance profiles, are directly retrieved. Others, including the metallicity and C/O ratio, are derived from the retrieved parameters using the expressions defined in Section ~\ref{sec:method}. We performed retrievals across nine model configurations listed in Table~\ref{tab2}. 
The clear atmosphere failed to reproduce the data spectrum given the worst fit among all the configurations.  Here, we focus on the top three best-fitting models:  
\texttt{Max\_met}, \texttt{Max\_met\_H$^{-}$\_signed}, \texttt{Max\_met\_H$^{-}$\_positive}. Each of these models offers a physically plausible solution that fits the observed spectrum. The top-ranked model is \texttt{Max\_met}, which incorporates a patchy cloud structure with a power-law slab, allows metallicity to vary freely, and an equilibrium H$^{-}$ profile.  The $\rm \Delta BIC$ suggests that this model is preferred over other models, with the closest “runner up” ( \texttt{Max\_met\_H$^{-}$\_signed}) having a $\rm \Delta BIC$ = 13.76 for free profile retrievals. The bolometric luminosity, effective temperature, gas-derived metallicity, radius, mass, and surface gravity inferred from the NIRISS \texttt{Max} spectrum are listed in Table~\ref{tab:derived_properties}.

\begin{table}
    \centering
    \caption{Derived Fundamental Parameters of
    LSR~J1835+3259.}
    \label{tab:derived_properties}
    \renewcommand{\arraystretch}{1.4}
    \begin{tabular}{lr}
        \hline
        \hline
        Parameter & Value \\
        \hline
        $T_{\rm eff}$ (K)
        & $2510.82^{+9.615}_{-9.788}$ \\
        $\log_{10}(L_{\rm bol}/L_{\odot})$
        & $-3.47^{+0.002}_{-0.002}$ \\
        $[\rm M/H]_{gas}$ (dex)
        & $-0.25^{+0.050}_{-0.045}$ \\
        $\log_{10}[g/({\rm cm\,s^{-2}})]$
        & $5.39^{+0.007}_{-0.008}$ \\
        Radius ($R_{\rm Jup}$)
        & $0.95^{+0.007}_{-0.007}$ \\
        Mass ($M_{\rm Jup}$)
        & $89.41^{+0.44}_{-1.01}$ \\
        \hline
    \end{tabular}
\end{table}

\begin{figure*}
	\includegraphics[width=1.8\columnwidth]{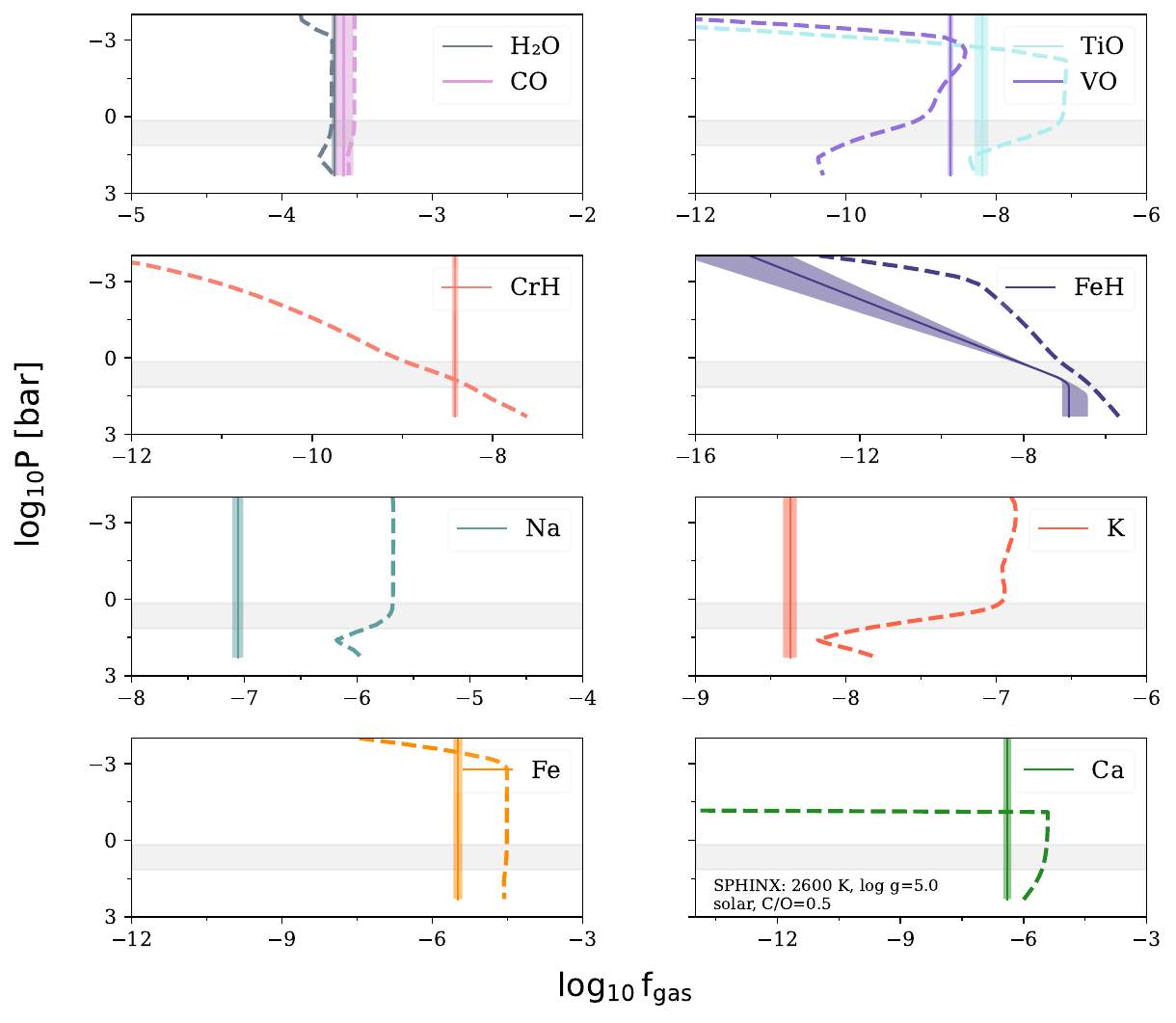}
    \caption{Vertical gas abundance profiles for the \texttt{Max\_met} model. Solid curves show the posterior medians, and coloured bands span the 16th--84th posterior percentiles. FeH is retrieved with a pressure-dependent abundance. Dashed curves show Brewster chemical-equilibrium profiles evaluated along the median retrieved temperature--pressure profile at the median gas-derived metallicity ($[\rm M/H]_{gas}$) and C/O ratio. The dashed Ca curve instead comes from a SPHINX model with $T_{\rm eff}=2600\,{\rm K}$, $\log g=5.0$, solar metallicity, and ${\rm C/O}=0.5$. The grey band indicates the estimated photospheric pressure range.}
    \label{exp1_gas_profiles}
\end{figure*}

\subsection{Retrieved Model Spectrum}

Figure \ref{fig3} presents the NRISS spectrum of LSR~1835+3259 alongside the median retrieved model spectra (upper panel), the residuals (normalized by the observational uncertainties), and the dominant gas opacities used in the retrieval model (bottom panel).  The larger residuals in the short wavelength is due to the poor fit of alkali, FeH lines and lower noise level (as shown with grey shaded region in the upper panel).

The median spectra and corresponding 1 $\sigma$ credible intervals are derived from 1000 posterior samples draws of each model. The median spectra from the \texttt{Max\_met}, \texttt{Max\_met\_H$^{-}$\_signed} and \texttt{Max\_met\_H$^{-}$\_positive} models are shown in cyan, red and purple, respectively. All three models reproduce the overall shape of the observed spectrum across the 1 to 2.8 $\mu m$ range, indicating a generally good fit. However, all models systematically fail to reproduce the spectra features in the 1.0–1.25 $\mu m$ region. Specifically, the mismatch in K I doublets around 1.2 $\mu m$  as illustrated gray dashed lines and the Feh absorption lines (iron dahed lines). The observed K~I absorption features at 1.17 and 1.25~$\mu$m are significantly deeper than predicted by the retrieval models. While this would normally favor a higher K abundance, the retrieval instead converges on a lower abundance because increasing K abundance also strengthens the pressure-broadened wings. If the adopted broadening prescription produces overly strong or extended wings, a higher abundance may improve the fit to the line cores while degrading the fit over a broader wavelength range. Consequently, the retrieval is driven toward lower K abundances, suggesting that the adopted line profile may not accurately reproduce the balance between the line-core and wing opacity. Noticeably, the large residual around 1.38 $\mu m$ may indicate a missing absorption feature that included in current model gas-list.

\subsection{Thermal Profile}

Figure \ref{fig_PT1_top3_pt} shows the retrieved pressure–temperature profiles along with the cloud vertical distributions. The comparison self-consistent P-T profiles are drawn from the Sonora grid of \citet{helling2008comparison} and the models of \citet{saumon2007physical}, assuming an effective temperature of 2400 K and a surface gravity of $\rm log g = 5.0$. The solid colored lines represent the median retrieved P-T profiles for the three leading models: the \texttt{Max\_met} model (blue), \texttt{Max\_met\_H$^{-}$\_signed} (red), and \texttt{Max\_met\_H$^{-}$\_positive} (purple). The shaded regions around each line indicate the 1 $\sigma$ and 2 $\sigma$ central credible intervals.

All three models shows consistent temperature structure and cloud vertical locations. The deep atmosphere (pressures below 10 bar) follows an adiabatic gradient. Above this region, the median PT profile departs substantially from the predictions of equilibrium grid models. At low pressures ($\rm log\ p \leq$ -1), the retrieved temperatures are considerably higher, nearly 300 K warmer than grid model predictions at the top of the atmosphere. The existence of hotter upper region may be explained by auroral heating. Aurorae can generate beams of energetic electrons, which deposit energy through collisions with atmospheric species, leading to localized heating. The energy is then redistributed throughout the upper layers of the atmosphere. Other processes such as acoustic-wave dissipation and magnetic reconnection can also heat the outer atmospheres of low-mass stars. Such heating can result in a thermal structure that deviates strongly from radiative-convective equilibrium and may even produce temperature inversions \citep{mamonova2026young}. The normalized contribution functions are shown in grey for $\lambda \leq 1.6\,\mu{\rm m}$ and blue for $\lambda > 1.6\,\mu{\rm m}$, approximately separating the wavelength regions below and above the H$^{-}$ bound-free cutoff. Longer wavelengths generally probe higher, cooler atmospheric layers. The few contribution functions at pressures below $10^{-2}$ bar arise primarily from wavelengths longer than $1.6\,\mu{\rm m}$. This also explained the weak constraint on the upper H$^{-}$ profile as only the weak continuum H$^{-}$ free-free opacity take in place in the longer wavelength.

\begin{figure}
	\includegraphics[width=1.\columnwidth]{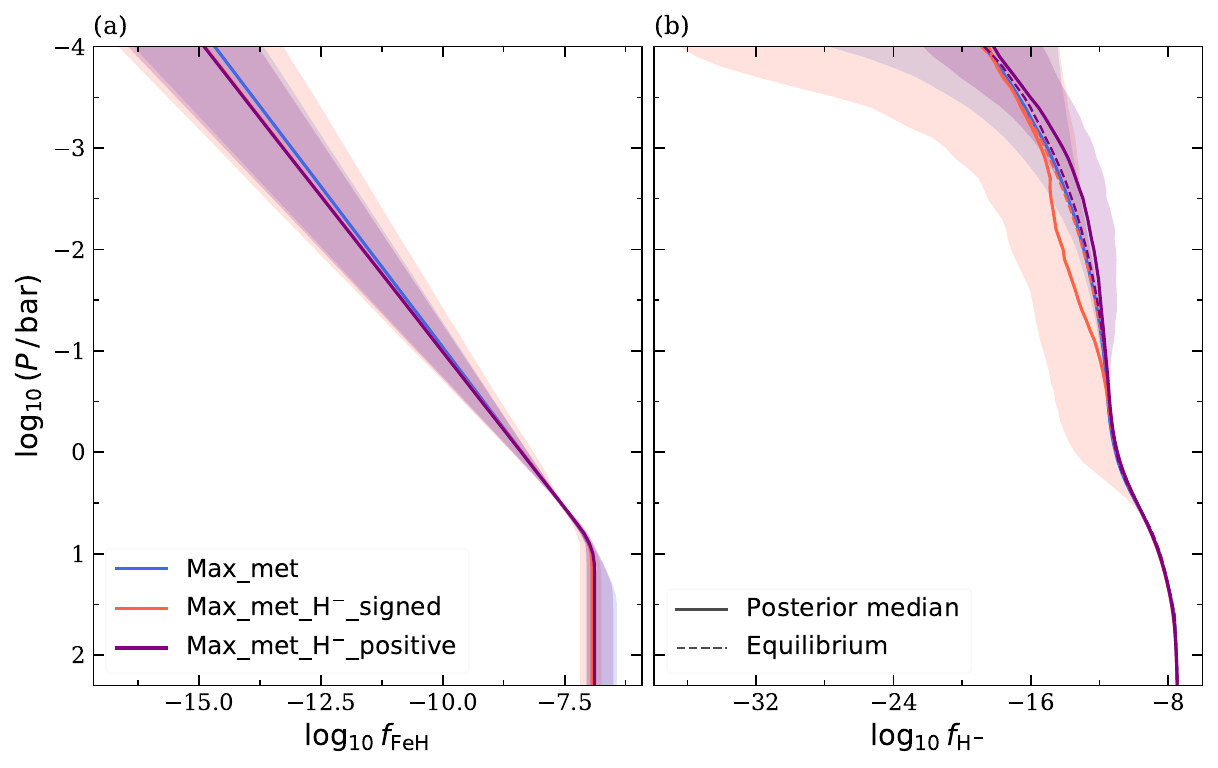}
    \caption{Comparison of the retrieved FeH and $\rm H^{-}$ abundance profiles for the \texttt{Max} spectrum under different $\rm H^{-}$ perturbation schemes. Panel~a: FeH profiles retrieved with the \texttt{Max\_met}, \texttt{Max\_met\_H$^{-}$\_signed}, and \texttt{Max\_met\_H$^{-}$\_positive} models. Panel~b: the blue curve shows the thermal-equilibrium $\rm H^{-}$ profile adopted in \texttt{Max\_met}, while the pink and red curves show the profiles retrieved with positive-only and signed perturbations, respectively.}
    \label{fig_top3gasprofile}
\end{figure}

\subsection{Gas Abundances and Bulk Properties}

Figure \ref{exp1_gas_profiles} presents the retrieved gas abundance profiles for the best-fitting model. Uniform-with-altitude parameterizations are used for $\rm H_{2}O$, CO, TiO, VO, CrH, Na, K, Fe, and Ca, while a gradient-based parameterization is adopted for FeH. Based on the methodology described in Section 3, we derive a median $[\rm M/H]_{gas}$ of $-0.25^{+0.05}_{-0.04}$ and C/O of $ 0.53^{+0.03}_{-0.03}$. The retrieved volume mixing ratios are shown alongside predictions from thermochemical equilibrium models, which are interpolated for the derived $[\rm M/H]_{gas}$ and C/O ratio. Solid colored bars represent the 1 $\sigma$ central credible intervals for each retrieved mixing ratio, while dashed lines indicate the model predictions. The location of the near-infrared photosphere is shown as a shaded gray region, representing the pressure levels contributing most to the emergent flux. The retrieved uniform-with-altitude volume mixing ratios for both $\rm H_{2}O$ and CO suggest they are the dominant molecular species, and they show reasonable agreement with thermochemical predictions. The steep declines in CrH and FeH volume mixing ratios in the grid model are the result of these species condensing out of the gas phase into solid compounds. Our gradient-based parameterization for FeH captures the rapid decline observed in equilibrium models, while the retrieved turning point occurs at a much deeper pressure level than predicted. The retrieved TiO and VO align well with model expectations, however, the retrieved abundances for Na and K are approximately one order of magnitude lower than the predicted values at the reference pressure of 1 bar. The atomic Fe and Ca are constrained in the atmosphere of LSR~J1835+3259 with dominant CaI aborsption lines around 1.97-1.99 $\mu m$ and FeI lines around 1.15 $\mu m$ (see Table 6 in \citealt{cushing2005infrared}).

Figure~\ref{fig_top3gasprofile} compares the FeH and $\rm H^{-}$ profiles retrieved from the \texttt{Max} spectrum using different $\rm H^{-}$ perturbation schemes. The FeH profiles are consistent across the three models, showing a sharp decline in abundance with decreasing pressure, with the onset of rainout occurring near 10~bar. All three models converge to a low background metallicity close to the lower boundary of the chemical-equilibrium grid. While the metallicity estimated from the retrieved gas abundances, $[\mathrm{M/H}]_{\rm gas}$, is mildly subsolar, the directly retrieved background metallicity is substantially lower, at $[\mathrm{M/H}]_{\rm bg}=-0.98^{+0.04}_{-0.01}$. The background metallicity strongly influences the shape of the equilibrium $\rm H^{-}$ profile. The retrievals favour reduced $\rm H^{-}$ opacity in the deeper layers, from which much of the near-infrared flux emerges, together with enhanced thermal production of $\rm H^{-}$ in the upper atmosphere, where the retrieved temperatures exceed those predicted by the equilibrium atmospheric models. The discrepancy between the abundance-derived and directly retrieved metallicities highlights the degeneracy among $\rm H^{-}$ continuum opacity, cloud properties, and temperature structure. It also raises the possibility that the adopted chemical-equilibrium treatment does not fully capture the processes governing the $\rm H^{-}$ abundance in this atmosphere, particularly if auroral processes contribute to its thermal or chemical structure. We discuss these issues further in Section~\ref{dis}.

\begin{figure*}
	\includegraphics[width=2.\columnwidth]{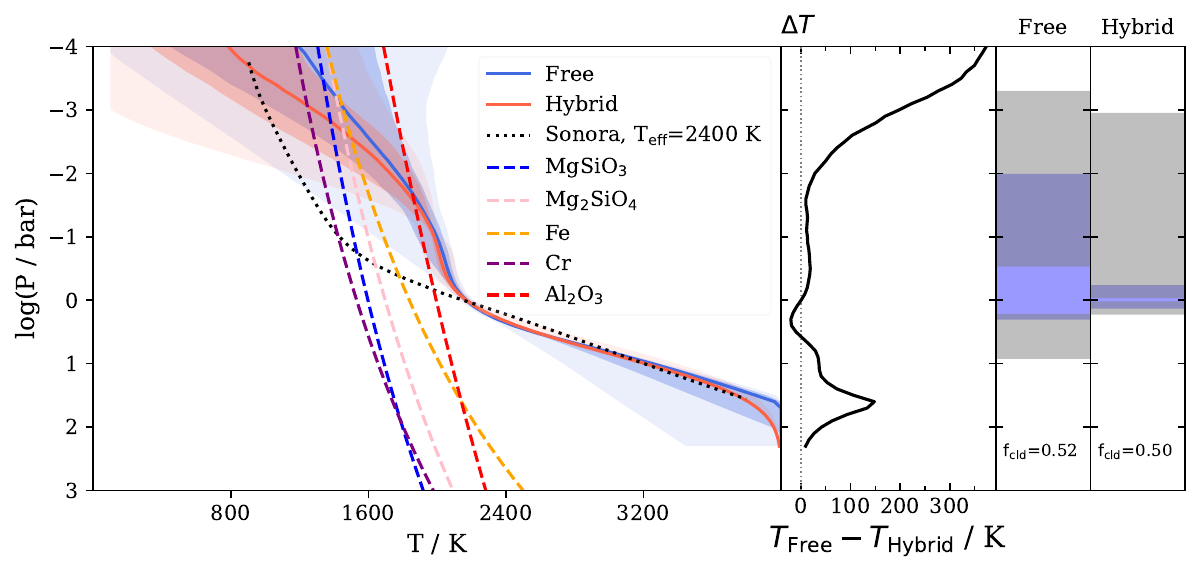}
    \caption{Retrieved P-T profiles and cloud pressure ranges for ``free'' and  ``hybrid'' profile. The left panel shows the median temperature profiles (solid curves), with dark and light shading indicating the 16th--84th and 2.4th--97.6th posterior percentile ranges, respectively. The dotted black curve shows the solar-metallicity Sonora reference profile with $T_{\rm eff}=2400\,{\rm K}$ and $\log g=5.25$. Dashed curves indicate solar-metallicity condensation boundaries. The middle panel shows the median temperature difference (``free'' minus  ``hybrid'). The vertical dotted line marks zero temperature difference. In the right panels, blue shading extends from the median cloud-base pressure to the cloud-top pressure inferred using the median thickness in log pressure. Each cloud panel is labeled with the median cloud covering fraction.}
        \label{fig_pt1_pt7_pt}
\end{figure*}

The \texttt{Max\_met} model fits the spectrum equally well using an equilibrium $\rm H^{-}$ profile. The models allowing $\rm H^{-}$ perturbations, \texttt{Max\_met\_H$^{-}$\_signed} and \texttt{Max\_met\_H$^{-}$\_positive}, exhibit distinct behavior. Relative to their equilibrium profiles (dashed lines in panel~b of Figure~\ref{fig_top3gasprofile}), the \texttt{Max\_met\_H$^{-}$\_signed} model reduces the $\rm H^{-}$ abundance at pressures of approximately $10^{-3}$--$10^{-1}$~bar, producing a relative enhancement near $10^{-3}$~bar. In contrast, the \texttt{Max\_met\_H$^{-}$\_positive} model directly increases the $\rm H^{-}$ abundance in the upper atmosphere. For the latter model, the perturbation is centered at $\log(P_{\rm ref}^{\rm H^{-}}/{\rm bar})=-2.46^{+0.80}_{-0.69}$, with a width parameter of $\Delta P_{\rm H^{-}}=1.05^{+0.96}_{-0.60}$ and an abundance perturbation factor of $H^{-}_{\rm pert}=1.74^{+2.02}_{-1.23}$. However, these perturbations are weakly constrained because the data have limited sensitivity to pressures below $10^{-2}$~bar, and neither perturbed model is statistically favored over the equilibrium model. Models adopting thermal-equilibrium $\rm H^{-}$ abundances nevertheless yield volume mixing ratios reaching approximately $10^{-12}$ at $10^{-3}$~bar, contributing appreciably to the continuum opacity in the upper atmosphere.

\subsection{Cloud Properties}

We tested a suite of cloud-free models, as listed in Table~\ref{tab2}. These models are disfavoured relative to the cloudy configurations, with the clear model yielding the largest $\Delta{\rm BIC}$. Without cloud continuum opacity, the retrieved temperature profile departs substantially from the adiabatic gradient and bends towards lower temperatures in the deep atmosphere (Figure~\ref{fig_clear_met_zero_PT}). The substantial improvement in the fit when an additional deep opacity source is included suggests that such opacity plays an important role in shaping the emergent spectrum of LSR~J1835+3259. This interpretation is consistent with the analysis of \citet{iyer2026sphinx}, who fitted SPHINX II atmospheric models to 32 mid- to late-type M dwarfs and found that cloud or dust opacity remains necessary at effective temperatures below approximately 2900~K, including those comparable to LSR~J1835+3259.

The right panel of Figure~\ref{fig_PT1_top3_pt} shows the retrieved vertical cloud distributions. Our preferred model adopts a patchy slab cloud structure, with similar retrieved covering fractions across the three leading models, clustering around 50\%. The shaded regions indicate the median cloud locations inferred from the final 2000 iterations of the \texttt{emcee} chains, corresponding to approximately 1.1 million samples. Across these models, the cloud base lies at pressures of order 1~bar, whereas the cloud top is less tightly constrained and can extend to pressures as low as $10^{-2}$~bar. For the preferred \texttt{Max\_met} model, the retrieved cloud-base pressure is $\log(P_{\rm pcs}/{\rm bar})=0.31^{+0.08}_{-0.62}$, and the cloud-thickness parameter is $\Delta P_{\rm pcs}=0.13^{+0.08}_{-0.07}$. The retrieved single-scattering albedo, $\omega_{\rm pcs}=0.40^{+0.31}_{-0.21}$, allows contributions from both absorption and scattering, while the total cloud optical depth is $\tau_{\rm pcs}=13.13^{+1.31}_{-3.59}$. Despite this substantial optical depth, the cloud primarily affects the short-wavelength portion of the spectrum because its steep opacity power-law index ($\sim -6$), strongly suppresses extinction at longer wavelengths. Consequently, its spectral influence is concentrated between 1 and 1.6~$\mu$m. This region also overlaps with the H$^{-}$ continuum opacity, suggesting a potential degeneracy between cloud and H$^{-}$ absorption within the observed bandpass.

\begin{figure*}
	\includegraphics[width=2.\columnwidth]{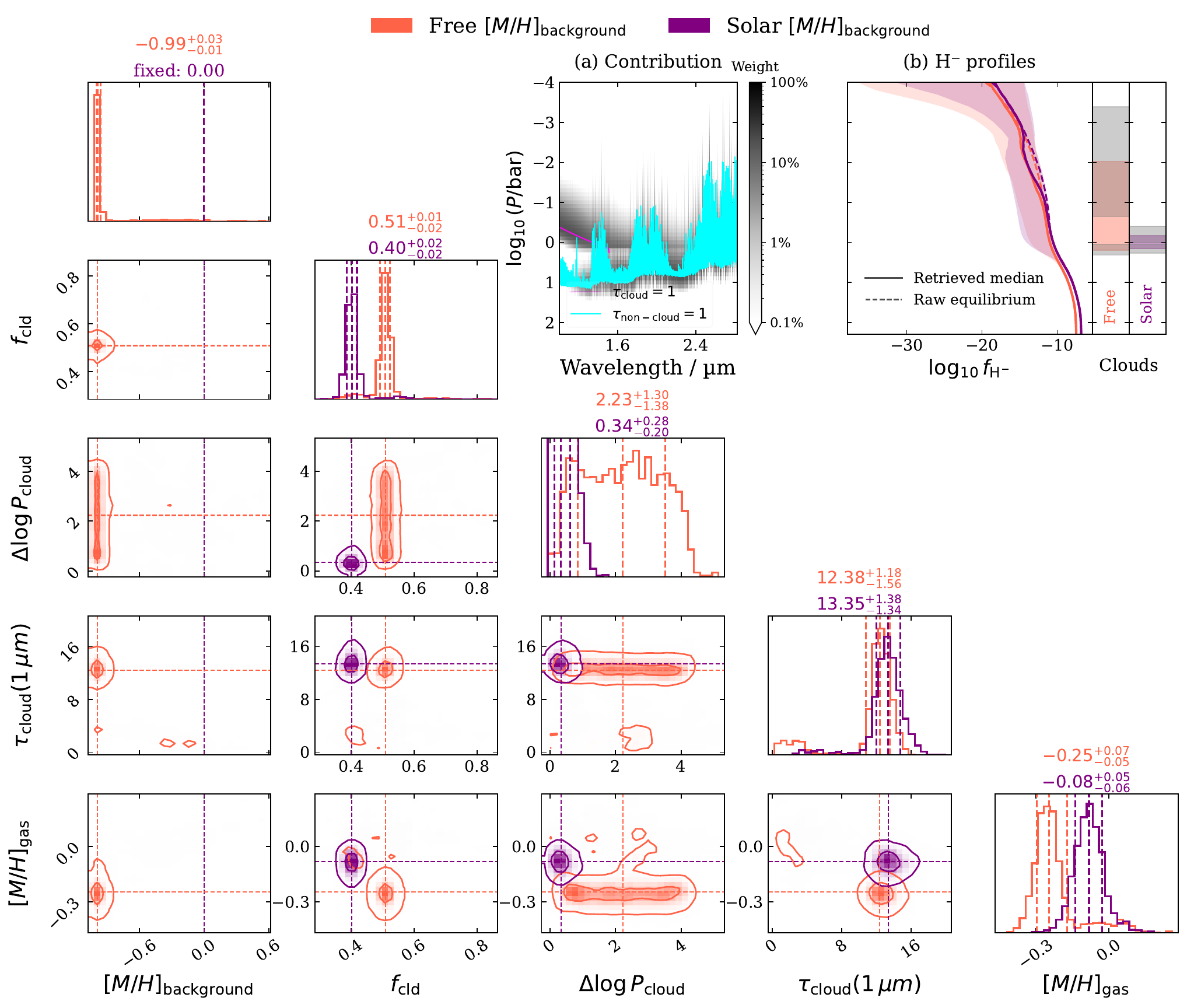}
    \caption{
    Comparison of the free and solar H$^{-}$ background-metallicity
    retrievals (tomato and purple, respectively).
    The corner plot shows the posterior distributions of
    $\rm [M/H]_{background}$, cloud covering fraction $f_{\rm cld}$,
    cloud thickness $\Delta\log P_{\rm cloud}$, cloud optical depth
    at $1\,\mu{\rm m}$, and gas-derived metallicity $\rm [M/H]_{gas}$.
    Colored annotations give the medians and 16th--84th percentile
    intervals; the solar background metallicity is fixed at zero.
    Panel (a) shows the cloudy-patch contribution diagnostic for the
    highest-posterior sample of the free-metallicity retrieval.
    The grayscale indicates fractional layer weights, normalized
    at each wavelength. Magenta and cyan curves mark the
    cloud and non-cloud optical-depth-unity pressures, respectively.
    Panel (b) compares the retrieved H$^{-}$ profiles:
    solid curves and shading show posterior medians and
    16th--84th percentile intervals, while dashed curves show
    the raw equilibrium medians before perturbation.
    Adjacent cloud panels show the median cloud-top and cloud-base
    pressures, with gray bands indicating their individual
    16th--84th percentile intervals.
    }
    \label{h-_cloud_degen}
\end{figure*}

The condensate species responsible for this opacity remains uncertain. Figure~\ref{fig_PT1_top3_pt} includes condensation curves for several species, calculated for a solar-composition gas following \citet{visscher2010atmospheric}. These curves indicate where condensation may be thermodynamically favored, although they do not establish whether clouds actually form. The intersection of the Al$_2$O$_3$ condensation curve with the retrieved P--T profile lies within the broadly inferred cloud region, but at a pressure approximately an order of magnitude lower than the retrieved cloud base. We therefore tested an Al$_2$O$_3$ cloud model, which produces a wavelength dependence of extinction qualitatively similar to that of the power-law cloud. As shown in Figure~\ref{fig_al2o3_cloud}, the retrieval favors very small particles, with nominal Hansen effective radius of a=0.004 $\mu$m and a dimensionless effective variance of b=0.83. The resulting extinction decreases rapidly with wavelength, concentrating the cloud's influence at the short-wavelength end of the spectrum. However, this model places the cloud base even deeper, at approximately 10~bar, where the retrieved temperatures are too high for Al$_2$O$_3$ to remain stable as a condensate. This discrepancy may reflect uncertainties in the inferred cloud location and the limitations of representing a dynamic, three-dimensional cloud structure with a simplified one-dimensional slab. Sedimentation could also extend the cloud opacity below the condensation level, producing a virga-like structure \citep{ackerman2001precipitating,rooney2022new,batalha2026condensation}. However, whether condensates could survive sufficiently far into these hotter layers to account for the inferred opacity requires further investigation.

\begin{figure*}
	\includegraphics[width=2.\columnwidth]{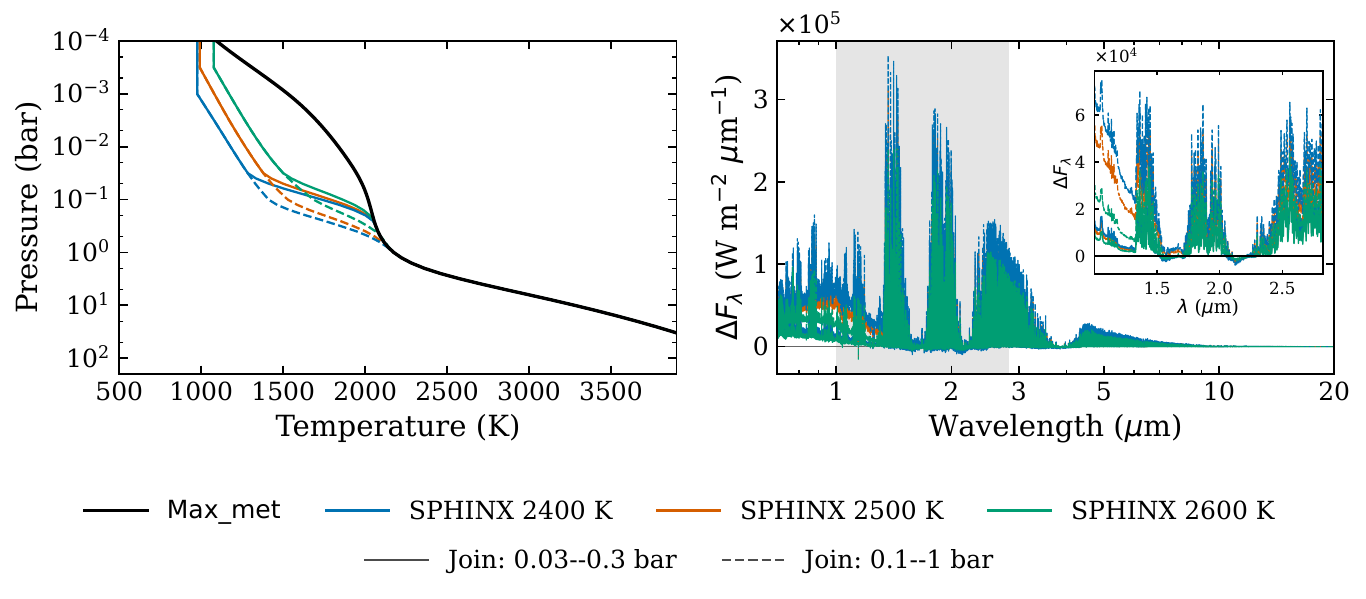}
    \caption{\textbf{Left panel.} Retrieved pressure--temperature profile for the
    selected posterior sample (black) and the reference profiles obtained by
    joining SPHINX profiles to the retrieved deep profile. Colours indicate the
    effective temperatures of the SPHINX grid models, and line styles indicate
    the pressure intervals over which the profiles are joined.
    \textbf{Right panel}. Differences in emergent surface flux density,
    $\Delta F_\lambda = F_{\lambda,\mathrm{retrieved}} -
    F_{\lambda,\mathrm{reference}}$, computed using the same retrieved chemistry
    and cloud properties for all profiles. The inset shows the flux differences
    over the wavelength range covered by the NIRISS data.}
    \label{excess_radiated_power}
\end{figure*}

Alternatively, the inferred cloud opacity may reflect unresolved atmospheric inhomogeneities. Magnetically driven spot-like regions can locally suppress temperatures and emergent flux \citep{lane2007rotational,schmidt2015boss,croll2016long,richey2020correlation}. In a one-dimensional model, such effects can be mimicked by either a cooler temperature structure or additional cloud opacity. The assumption of a single-column, disk-homogeneous atmosphere therefore limits the model’s ability to capture these processes. A multi-component P–T parameterization would likely help disentangle these degeneracies.

\subsection{Sensitivity to Thermal Profile Parameterizations}

In order to assess whether the retrieval results remain consistent across different assumptions about the atmospheric thermal structure, we ran a second suite of retrievals (listed in Table~\ref{tab2}) using the ``hybrid'' profiles. The ``hybrid''  retrievals gives consistent model ranking sequence as  ``free''  retrievals, with cloud-free atmosphere being the last favored models and \texttt{Max\_met} of a patchy-cloud model with a power-law slab cloud, free metallicity and equilibrium H$^{-}$ profile being the best-fitting models, which suggests our results are not strongly dependent on the underlying thermal profile model.

In this section, we focus on the best-fitting model of \texttt{Max\_met}.
Generally,  ``free''  and `hybrid'' produce consistent atmosphere configuration : a patchy cloud  atmosphere, with warmer upper atmosphere compared to the grid models, and very low background metallicity (approaching -1). The left panel of Figure~\ref{fig_pt1_pt7_pt} shows a comparison between the
retrieved ``free''  thermal profile and
the ``hybrid'' thermal profile while the middle panel of Figure~\ref{fig_pt1_pt7_pt}
shows the differences between the two. The profiles agree within the uncertainties except below a pressure of 10$^{-3}$bar where
median ``free'' profile is hotter by up to 200 K. The right panel compares the vertical distribution 
of cloud. The cloud base is sightly deeper and more extent for ``free''  retrievals, with both converged to around 50$\%$ cloud coverage. Both retrievals give cloud optical thickness  confined to short wavelength, we discuss this further in the next subsection.

\begin{figure*}
	\includegraphics[width=2.1\columnwidth]{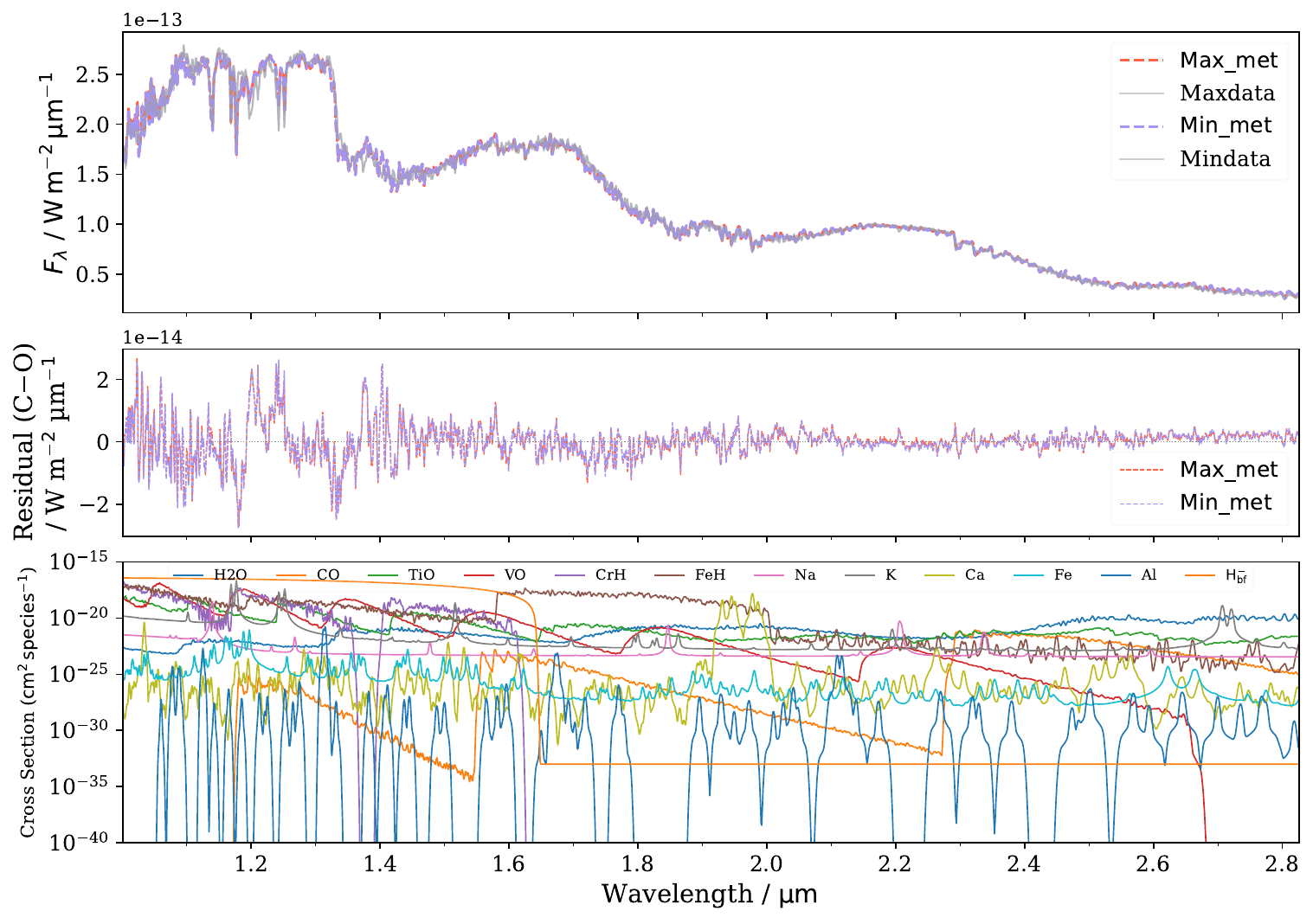}
    \caption{Spectral fits to the \texttt{Max} and \texttt{Min}  state.
    Top: grey curves show the observed spectra; coloured dashed curves
    show the models at the highest-posterior retained samples.
    Dark and light shaded bands indicate the pointwise 16th--84th and
    2.4th--97.6th percentile intervals of the model spectra, respectively.
    Middle: model-minus-data residuals for each observation, with the
    dotted line marking zero.
    Bottom: absorption cross sections of the indicated species at
    $T=2000$ K and $P=1$ bar, including H$^{-}$ bound-free absorption.}

    \label{max_min_spectra}
\end{figure*}

\subsection{Degeneracies among \texorpdfstring{$\mathrm{H}^{-}$}{H-}
Opacity, Background Metallicity, and Cloud Properties}\label{dis}

Continuum opacity from $\mathrm{H}^{-}$ can be difficult to
distinguish from wavelength-dependent cloud opacity, introducing
degeneracies into atmospheric retrievals. Previous transmission
studies of hot Jupiters have highlighted this ambiguity.
For WASP-17b, \citet{alderson2022comprehensive} noted that the
spectral downturn near $1.6\,\mu{\rm m}$ motivating the inclusion
of $\mathrm{H}^{-}$ could also arise from patchy clouds, although
their retrievals statistically disfavoured that cloud configuration.
Using JWST/NIRISS-SOSS observations of the same planet, \citet{louie2025jwst} discussed how a sigmoid cloud-opacity
prescription can mimic the broad wavelength dependence of
$\mathrm{H}^{-}$ bound-free absorption. 
These results highlight that the extent of the degeneracy
depends on the adopted cloud prescription and the available
wavelength coverage. Although these studies concern transmission spectra, they motivate examining whether similar trade-offs affect our
emission retrievals of LSR~J1835+3259. Here, the potential
degeneracy also involves the background metallicity used to
calculate the equilibrium $\mathrm{H}^{-}$ abundance, since
changing this quantity modifies the continuum opacity against
which the cloud properties and thermal structure are inferred.
We therefore examine how the retrieved $\mathrm{H}^{-}$ profile
and cloud structure respond to the assumed background chemistry.

The metallicity inferred from the retrieved gas abundances for both the \texttt{Max} and \texttt{Min} spectra is sightly subsolar ($[\rm M/H]_{gas} \sim -0.25$), while the retrieved surface gravity is relatively high. This is consistent with \citet{pike2026jwst}, who fitted the same JWST dataset with atmospheric grid models and likewise concluded that LSR~J1835+3259 is an older, high-gravity ultracool dwarf. This interpretation is further supported by the absence of the Li~I 6708~\AA\ absorption line. Using high-resolution spectroscopy (R = 31,000), \citet{reiners2009volume} detected no lithium in LSR~J1835+3259, indicating that lithium has been depleted and supporting an older age. The inferred subsolar metallicity is therefore broadly consistent with LSR~J1835+3259 being an older member of the Galactic population.

The background metallicity used to calculate the equilibrium
$\mathrm{H}^{-}$ abundance differs substantially from the metallicity
inferred from the retrieved gas abundances. To investigate this
difference, we compare two retrievals of the \texttt{Max} spectrum
that both allow signed perturbations to the $\mathrm{H}^{-}$ profile:
one with a free background metallicity and the other with the
background metallicity fixed at solar.

Panel b in Figure~\ref{h-_cloud_degen} compares the resulting posterior distributions, $\mathrm{H}^{-}$ profiles, and cloud pressure extents. In both cases, the retrievals favor a depletion of $\rm H^{-}$ opacity between 1-100 bar. The model reduces $\rm H^{-}$ abundance in the deep atmosphere by giving a negative perturbation together with a cloud-introduced continuum opacity.  Allowing the background metallicity to vary favors a solution near
$[\rm M/H]_{bg} \simeq-0.99$, accompanied by greater cloud
coverage and vertical extent. The median cloud covering fraction
increases from approximately $0.40$ in the solar-background retrieval
to $0.51$ in the free-background retrieval, while the cloud thickness
increases from approximately $0.34$ to $2.23$ dex in pressure.
The cloud optical depth at $1\,\mu{\rm m}$, however, decreases
slightly, from approximately $13.35$ to $12.38$.
Thus, the change involves the cloud geometry and covering fraction,
rather than a simple increase in total cloud optical depth.
The gas-derived metallicities remain mildly subsolar,
with median values of approximately $-0.08$ and $-0.25$ for the
solar- and free-background retrievals, respectively. These changes indicate that the inferred cloud structure is sensitive
to the assumed $\mathrm{H}^{-}$ background chemistry, consistent with
a degeneracy between the $\mathrm{H}^{-}$ continuum and cloud
properties. Panel a in Figure~\ref{h-_cloud_degen} shows the contribution diagnostic of cloud. The power-law cloud contribution are confined to short wavelength ($\le 1.6 \mu$m), which coincide with the opacity range of $\mathrm{H}^{-}_{\rm bf}$. This confined cloud contribution also happens for physical $\rm Al_{2}O_{3}$ cloud. The retrieval favours very small particles, which resulting extinction decreases rapidly with wavelength, concentrating the cloud's influence at the short-wavelength end of the spectrum (see Figure~\ref{fig_al2o3_cloud}). Beside of this wavelength-dependent cloud opacity, the  cloud covering fraction changes the relative weighting of cloudy and clear spectra, rather than adding opacity uniformly throughout the atmosphere. Thus, the resulting trade-off involves the vertical opacity distribution, patch coverage, and thermal
structure.

The retrieved $\rm H^{-}$ abundance at 1 bar is roughly half a dex lower than predicted by solar-metallicity equilibrium models. $\rm H^{-}$ opacity becomes significant when both atomic hydrogen and free electrons are abundant. Even though the free retrieved $\rm [M/H]_{bg}$ approaches its lower prior boundary of $-1$, this low value of $\rm [M/H]_{bg}$ should consequently not be interpreted as a measurement of the bulk atmospheric metallicity as it only serves as a proxy for the electron density necessary to suppress $\rm H^{-}$ opacity at deep atmosphere.
Rather than truly low metallicity, LSR~J1835+3259’s atmosphere may simply have a lower ionization fraction than assumed in equilibrium models. One possibility is that $\rm H^{-}$ begins to deplete deeper than 1 mbar due to mutual neutralization with positive ions, despite rising free electron and hydrogen atom abundances. Another is photodetachment, which could significantly reduce $\rm H^{-}$ abundance in the upper atmosphere but is neglected in standard grid models \citep{lothringer2018extremely}. Recent work by \citet{fossati2020data,fossati2021non} also suggests that inaccurate $\rm H^{-}$ modeling or neglect of non-local thermodynamic equilibrium (NLTE) effects may significantly bias retrieval outcomes, particularly by overestimating $\rm H^{-}$ abundance through artificially increased ionization fractions. Testing whether departures from equilibrium chemistry contribute to this behavior requires explicit physical modeling beyond the present retrieval.

Unresolved horizontal temperature heterogeneity provides another
possible explanation for the inferred continuum properties. Cool magnetic
regions in M-dwarf atmospheres could alter the electron supply and hydrogen
partitioning, potentially reducing the local $\mathrm{H}^{-}$ abundance
without a change in background metallicity. Our retrieval allows patchy cloud coverage but adopts a common temperature and gas-abundance structure for both patches.
It may therefore absorb spectral signatures of temperature
heterogeneity into the inferred cloud properties,
$\rm [M/H]_{bg}$, and $\mathrm{H}^{-}$ perturbation. Testing it requires temperature-inhomogeneous forward models.

\subsection{Energetic implications of the retrieved thermal structure}
\label{sec:auroral_energy}

LSR~J1835+3259 exhibits pulsed radio emission associated with auroral activity \citep{kao2016auroral,kao2018strongest}. Electrons accelerated along magnetic field lines can precipitate into the atmosphere, depositing energy and potentially altering its thermal structure and chemistry. Our retrievals favour an upper atmosphere warmer than predicted by the adopted radiative--convective equilibrium models, raising the possibility of auroral heating. We therefore investigate whether auroral electron precipitation could supply the energy associated with the inferred warming.

Following the approach of \citet{nasedkin2025jwst}, we estimate the excess radiated power by comparing the emergent spectrum of the retrieved atmosphere with spectra calculated using reference temperature profiles. We construct these profiles from SPHINX grid models with effective temperatures of $2400$--$2600\,{\rm K}$, joined to the retrieved deep-atmospheric profile at two selected pressure levels near the onset of the upper-atmospheric temperature divergence. Where the retrieval pressure grid extends to pressures below those covered by SPHINX, we extrapolate the reference profiles isothermally. We retain the retrieved chemical abundances and cloud properties in all comparisons to isolate the spectral effect of changing the temperature profile. The excess radiated power is then calculated by integrating the difference between the retrieved and reference spectra over $0.7$--$20\,\mu{\rm m}$ and multiplying by the surface area of the object.

As shown in Figure~\ref{excess_radiated_power}, the retrieved atmosphere emits more radiation over this wavelength range than the adopted reference atmospheres. For the selected retrieval sample, the estimated excess is approximately $(1.3$--$4.9)\times10^{21}\,{\rm W}$ across the reference profiles and joining pressures considered. This exceeds the upper end of the radio-inferred auroral electron-beam power, $10^{17}$--$10^{19}\,{\rm W}$ \citep{hallinan2015magnetospherically}, by approximately two to three orders of magnitude. If this excess represents a sustained additional luminosity at fixed intrinsic energy supply, electron precipitation at the quoted beam powers would be insufficient to meet the energy requirement.

\begin{figure*}
	\includegraphics[width=2.1\columnwidth]{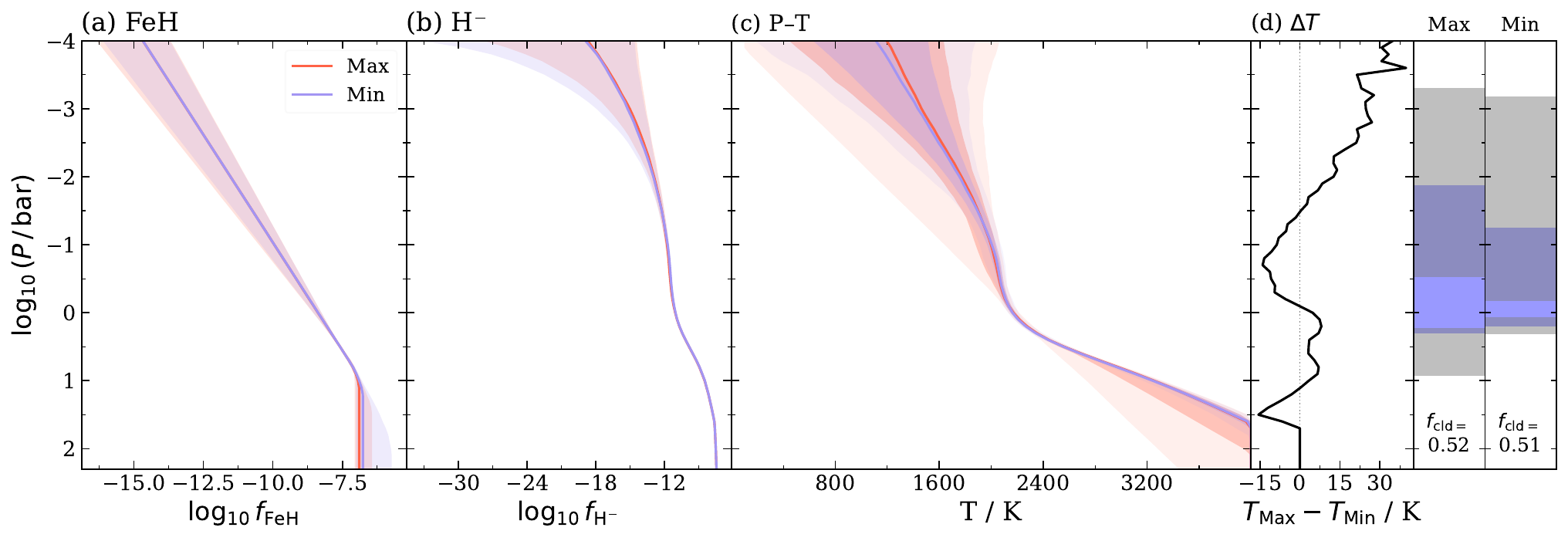}
    \caption{Comparison of the maximum-flux (Max) and minimum-flux (Min)
    PT1 retrievals: FeH abundance profiles (left), H$^{-}$ abundance
    profiles (centre-left), P--T profiles (centre-right), and cloud
    pressure extents (right). All panels share a pressure axis increasing
    downward. Solid curves show posterior medians; shaded bands indicate
    the 16th--84th percentile intervals, with additional lighter
    2.4th--97.6th percentile bands for the P--T profiles.
    Blue cloud regions span the median cloud-top and cloud-base pressures;
    grey bands show their respective 16th--84th percentile intervals.
    The median cloud covering fraction, $f_{\rm cld}$, is indicated
    for each retrieval.}

    \label{max_min_FeH_H_PT}
\end{figure*}

The radio-inferred beam power assumes an efficiency of $10^{-2}$--$10^{-4}$ for converting electron-beam power into escaping radio emission. A lower effective efficiency would imply a larger beam power for the same observed radio luminosity. For an illustrative radio power of $10^{15}\,{\rm W}$, supplying the estimated excess entirely through electron-beam heating would require a radio efficiency of approximately $(2$--$8)\times10^{-7}$, even assuming that all of the beam power is converted into atmospheric heat. This is approximately two orders of magnitude below the efficiency of $\sim10^{-4}$ associated with Jupiter's auroral oval, where most of the precipitating electron energy is dissipated in the atmosphere and radiated at infrared, far-ultraviolet, and optical wavelengths \citep{bhardwaj2000auroral}.

Under these assumptions, the apparent energy shortfall suggests a possible contribution from additional heating or atmospheric energy transport. Candidate processes include Joule heating \citep{muller2019atmospheric,muller2025temperatures} and acoustic-wave dissipation \citep{narain1996chromospheric}. These processes can deposit or redistribute energy within the atmosphere, but assessing their contributions requires an explicit accounting of the available energy sources. Our spectral comparison serves as a diagnostic of the radiative consequences of the inferred warming, rather than a direct measurement of the required heating power. 
Confirming the need for additional heating requires coupled
calculations of electron-beam deposition and atmospheric energy
balance, comparing heated and unheated atmospheres at the same
intrinsic flux. Such an approach was adopted by
\citet{zuckerman2026can}, whose beam models produced temperature
inversions at lower pressures than those inferred for two other
ultracool dwarfs. \citet{smith2026understanding} found that reproducing the thermal inversion in CWISEP J1935-1546 requires substantially greater energy deposition than predicted by the brown dwarf auroral-heating models. These findings motivate a similar investigation for LSR~J1835+3259 to assess whether physically plausible electron beams can reproduce both the magnitude and pressure dependence of the retrieved warming.

\section{Atmospheric Retrievals of the Extreme-State Spectra}
\label{sec:com}

The spectral differences between the \texttt{Max} and \texttt{Min} states of LSR~J1835+3259 are subtle. In the previous section, we performed retrievals on the \texttt{Max} spectrum using different parameterizations of the $\mathrm{H}^{-}$ opacity profile. To investigate potential drivers of the observed variability, we apply the same suite of retrieval experiments to the \texttt{Min} spectrum. We then compare the retrieved gas abundances, thermal structures, and cloud distributions and optical properties to assess which atmospheric components may contribute to the spectral differences.

Figure~\ref{max_min_spectra} compares the best-fitting model spectra for the \texttt{Max} and \texttt{Min} states using the preferred parameterization adopted in \texttt{Max\_met}. The two spectra are remarkably similar, with only subtle differences in their absorption features. The largest residuals occur at shorter wavelengths, where imperfect fits to the alkali and FeH features coincide with smaller observational uncertainties. Despite the similarity of the spectra, the retrievals yield differences in the inferred thermal structure, chemical abundances, and cloud properties.

\subsection{Differences in Thermal Structure, Chemistry, and Clouds}

Figure~\ref{max_min_FeH_H_PT} compares the retrieved $\mathrm{H}^{-}$ and FeH abundance profiles, thermal structures, and cloud distributions for the \texttt{Max} and \texttt{Min} states using the preferred model parameterization. The $\mathrm{H}^{-}$ and FeH abundance profiles show no clear differences between the two states. The retrieved pressure--temperature profiles agree closely in the deep atmosphere and begin to diverge at pressures lower than about 10$^{-1}$~bar, although they remain consistent within the $1\sigma$ uncertainties. The contribution functions in Figure~\ref{fig_PT1_top3_pt} indicate that the spectra probe these low-pressure layers at some wavelengths, so temperature differences there could contribute to the observed spectral variability between the two states. Overall, the retrieved gas volume mixing ratios are similar, with differences of less than 0.5~dex between the median abundances of FeH, TiO, alkalis, and atomic species. Within the retrieved uncertainties, we find no statistically significant chemical differences between the two states.

The retrieved cloud properties exhibit more pronounced differences. The \texttt{Max} spectrum favours an optically thick, patchy cloud layer with a relatively confined vertical extent, whereas the \texttt{Min} spectrum favours a more vertically extended layer with a slightly greater optical thickness. Nevertheless, the cloud covering fraction and cloud-base pressure remain consistent between the two retrievals, with approximately 50\% cloud coverage and a cloud base near 1~bar.

\subsection{Implications and Limitations of Extreme-State Retrievals}

The comparison of two spectra that differ by only approximately 5\% at 1~$\mu$m provides a test of the sensitivity of atmospheric retrievals to modest spectral variability. The inferred differences suggest possible contributions from changes in the upper-atmospheric thermal structure together with variations in cloud vertical extent, optical thickness, and potentially alkali abundances. This interpretation is broadly consistent with recent forward-modelling analyses of the full dataset \citep{pike2026jwst}. However, the extreme-state retrievals alone do not uniquely identify the physical mechanisms responsible for the variability.

Although the retrievals yield differences in atmospheric parameters, the current framework may not reliably distinguish the physical origins of such small spectral changes. Our forward model does not fully reproduce all features of this warm ultracool dwarf's spectrum. For example, the best-fitting models struggle to reproduce the K~I and Na~I doublets between 1.0 and 1.25~$\mu$m. The differences between the retrieved and grid-based $\mathrm{H}^{-}$ profiles also require further investigation. These discrepancies may reflect limitations in the adopted physical assumptions, including a one-dimensional atmospheric structure, local thermodynamic equilibrium, and simplified cloud prescriptions. Such limitations can complicate the interpretation of variability, particularly when thermal structure, chemistry, and clouds are coupled through three-dimensional atmospheric dynamics, as predicted by general circulation models \citep{tan2019atmospheric,tan2021atmospheric_b,tan2021atmospheric_a,lee2023dynamically,lee2024dynamically}.

Independent retrievals of only two extreme states also provide limited information about the temporal evolution of the atmosphere. They cannot constrain the phase relationships among atmospheric components, and apparent differences between the retrieved states may partly reflect parameter degeneracies or compensation for model deficiencies. Extending the analysis to all 475 spectra would provide more complete temporal sampling, but performing an independent retrieval for every spectrum is computationally demanding. More scalable approaches are therefore needed to exploit the information contained in time-series spectroscopy. Recent methods include Doppler imaging to reconstruct surface brightness maps \citep{chen2024global}, light-curve clustering to associate variability patterns with atmospheric pressure levels \citep{biller2024jwst,chen2025jwst,mccarthy2025jwst}, and atmospheric retrievals at selected epochs \citep{nasedkin2025jwst}. These complementary approaches have provided new insights into variability in substellar atmospheres. In Paper~II, we aim to analyses the full time-series dataset using \texttt{Tempawral}, a retrieval framework based on eigen-spectra decomposition \citep{wang2026tempawral}. This framework jointly models the time series by introducing time-dependent perturbations to a flexible set of atmospheric parameters. It enables quantitative tests of the contributions of temperature, chemistry, and clouds to the observed variability, including their relative amplitudes and phase relationships.

\begin{table}
\centering
\begin{threeparttable}
\caption{Posterior medians and central 68\% credible intervals for the
Max and Min PT1 retrievals without H$^{-}$ perturbations.\tnote{a}}
\label{tab:pt1_max_min_parameters}
\renewcommand{\arraystretch}{1.5}
\begin{tabular}{|l|r|r|}
\hline\hline
\textbf{Parameter} & \textbf{Max} & \textbf{Min} \\
\hline
$\log_{10} f_{\mathrm{H_2O}}$ & $-3.65^{+0.02}_{-0.02}$ & $-3.65^{+0.02}_{-0.02}$ \\
$\log_{10} f_{\mathrm{CO}}$ & $-3.59^{+0.07}_{-0.06}$ & $-3.60^{+0.07}_{-0.06}$ \\
$\log_{10} f_{\mathrm{TiO}}$ & $-8.19^{+0.08}_{-0.10}$ & $-8.21^{+0.09}_{-0.12}$ \\
$\log_{10} f_{\mathrm{VO}}$ & $-8.61^{+0.03}_{-0.03}$ & $-8.62^{+0.03}_{-0.03}$ \\
$\log_{10} f_{\mathrm{CrH}}$ & $-8.41^{+0.03}_{-0.04}$ & $-8.40^{+0.04}_{-0.03}$ \\
$\log_{10} f_{\mathrm{FeH,ref}}$ & $-6.89^{+0.46}_{-0.17}$ & $-6.78^{+0.93}_{-0.24}$ \\
$\log_{10} f_{\mathrm{Fe}}$ & $-5.48^{+0.08}_{-0.09}$ & $-5.47^{+0.08}_{-0.09}$ \\
$\log_{10} f_{\mathrm{Ca}}$ & $-6.39^{+0.10}_{-0.10}$ & $-6.43^{+0.10}_{-0.09}$ \\
$\log_{10} f_{\mathrm{Al}}$ & $-6.92^{+0.49}_{-2.40}$ & $-6.70^{+0.40}_{-1.10}$ \\
$\log_{10} f_{\mathrm{Na}}$ & $-7.06^{+0.05}_{-0.05}$ & $-7.07^{+0.05}_{-0.05}$ \\
$\log_{10} f_{\mathrm{K}}$ & $-8.37^{+0.05}_{-0.05}$ & $-8.39^{+0.05}_{-0.04}$ \\
$\log_{10}(P_{\mathrm{ref}}^{\mathrm{FeH}}/\mathrm{bar})$ & $0.94^{+0.37}_{-0.16}$ & $1.02^{+0.66}_{-0.21}$ \\
$\alpha_{\mathrm{FeH}}$ & $0.63^{+0.11}_{-0.11}$ & $0.63^{+0.10}_{-0.10}$ \\
$\log_{10}(g/\mathrm{cm\,s^{-2}})$ & $5.392^{+0.007}_{-0.008}$ & $5.396^{+0.007}_{-0.008}$ \\
$(R/D)^2\;[10^{-19}]$ & $1.487^{+0.023}_{-0.022}$ & $1.472^{+0.022}_{-0.021}$ \\
$\Delta\lambda\;[10^{-4}\,\mu\mathrm{m}]$ & $-4.64^{+0.31}_{-0.32}$ & $-4.58^{+0.34}_{-0.34}$ \\
$\log f$\tnote{b} & $-28.533^{+0.015}_{-0.015}$ & $-28.525^{+0.016}_{-0.015}$ \\
$\gamma$ & $4867.22^{+98.13}_{-184.90}$ & $4840.48^{+123.60}_{-259.05}$ \\
$f_{\mathrm{cld}}$ & $0.523^{+0.014}_{-0.015}$ & $0.510^{+0.013}_{-0.015}$ \\
$\tau_{\mathrm{pcs}}$ & $13.48^{+1.20}_{-1.00}$ & $12.70^{+1.20}_{-1.05}$ \\
$\log_{10}(P_{\mathrm{pcs}}/\mathrm{bar})$ & $0.20^{+0.09}_{-0.09}$ & $0.21^{+0.10}_{-0.15}$ \\
$\Delta\log_{10}P_{\mathrm{pcs}}$ & $0.18^{+0.23}_{-0.12}$ & $1.43^{+1.90}_{-1.10}$ \\
$\omega_{\mathrm{pcs}}$ & $0.49^{+0.13}_{-0.18}$ & $0.32^{+0.18}_{-0.19}$ \\
$\alpha_{\mathrm{pcs}}$ & $-5.98^{+0.04}_{-0.02}$ & $-5.97^{+0.05}_{-0.02}$ \\
$\rm [M/H]_{\mathrm{background}}$ & $-0.993^{+0.013}_{-0.006}$ & $-0.991^{+0.014}_{-0.007}$ \\
\hline
\end{tabular}
\begin{tablenotes}\footnotesize
\item[a] Temperature knots are omitted.
\item[b] The tolerance parameter is the base-10 logarithm of the added
variance in the squared flux units of the observations.
\end{tablenotes}
\label{tab3}
\end{threeparttable}
\end{table}

\section{SUMMARY}\label{sec:sum}

We present an atmospheric retrieval analysis of the auroral ultracool dwarf LSR~J1835+3259 using JWST/NIRISS-SOSS time-series spectroscopy over 1--2.8~$\mu$m. We apply gas-abundance parameterizations incorporating rainout and possible departures from thermal-equilibrium $\rm H^{-}$ chemistry to two spectra representing the maximum and minimum variability states. Our main findings are as follows:

\begin{enumerate}

\item Both the \texttt{Max} and \texttt{Min} spectra favour upper atmospheres approximately 300~K warmer than radiative--convective equilibrium predictions at pressures below $\sim10^{-2}$~bar. Our estimated power required to sustain this warmer atmosphere exceeds the radio-inferred auroral electron-beam power by approximately two orders of magnitude. Under the adopted assumptions, this shortfall suggests that electron-beam heating alone is insufficient, and that additional heating or atmospheric energy transport may be needed. Possible contributors include Joule heating and wave dissipation.

\item Models adopting thermal-equilibrium $\rm H^{-}$ abundances reproduce both spectra well. The warmer upper atmosphere supports $\rm H^{-}$ volume mixing ratios reaching approximately $10^{-12}$, contributing appreciably to the continuum opacity. This enhancement is consistent with a thermal response to the retrieved temperature structure. Neither extreme-state spectrum provides statistically compelling evidence for an additional non-thermal $\rm H^{-}$ enhancement. We also constrain the abundances of atomic Fe and Ca in the atmosphere of LSR~J1835+3259, extending our characterization of its gas composition beyond molecular species and alkalis.

\item The background metallicity parameter controlling the equilibrium $\rm H^{-}$ profile approaches the lower boundary of the grid, but we do not interpret this as robust evidence for a strongly metal-poor atmosphere. Instead, it reflects degeneracies among $\rm H^{-}$ opacity, cloud opacity, and metallicity in the near-infrared. Within this parameterization, lower metallicity may act as a proxy for reduced photospheric electron density. Departures from the adopted equilibrium chemistry could also affect the $\rm H^{-}$ abundance, but the present retrievals cannot identify a specific mechanism.

\item Applying the same retrieval framework to the \texttt{Max} and \texttt{Min} spectra yields broadly consistent gas abundances, including FeH and $\mathrm{H}^{-}$, with no statistically significant chemical differences. Both states favour upper atmospheres warmer than predicted by radiative--convective equilibrium models, although their retrieved median thermal profiles begin to diverge at pressures below approximately 10~mbar. The cloud layer is more vertically extended in the \texttt{Min} state, while the cloud covering fraction and cloud-base pressure remain consistent between the two states. Differences in thermal structure and cloud properties may contribute to the observed spectral variability, but parameter degeneracies prevent a unique attribution.

\end{enumerate}

This analysis demonstrates the potential of atmospheric retrievals to probe subtle atmospheric differences associated with spectral variability in LSR~J1835+3259. However, retrievals of two extreme-state spectra alone cannot establish the temporal evolution or phase relationships of these changes. Although both states favour elevated thermal-equilibrium $\mathrm{H}^{-}$ abundances in the upper atmosphere, the uncertainties preclude a firm determination of the differences between them. Analysis of the full time series is therefore needed to constrain the relationships among temperature, chemistry, and cloud variability and to assess their possible connection to auroral processes.

\section*{Acknowledgements}
FW and BB acknowledge support from UK Research and Innovation Science and Technology Facilities Council [ST/X001091/1].

\section*{Data Availability}
The JWST/NIRISS-SOSS data used in this
work were obtained under JWST programme 1874 and are publicly
available through the Mikulski Archive for Space Telescopes (MAST)
at \url{https://doi.org/10.17909/vab4-my53}.



\bibliographystyle{mnras}
\bibliography{example} 

@inproceedings{linsky1980stellar,
  title={Stellar chromospheres},
  author={Linsky, Jeffrey L},
  booktitle={International Astronomical Union Colloquium},
  volume={51},
  pages={248--277},
  year={1980},
  organization={Cambridge University Press}
}

@article{route2016second,
  title={The second Arecibo search for 5 GHz radio flares from ultracool dwarfs},
  author={Route, Matthew and Wolszczan, Alexander},
  journal={The Astrophysical Journal},
  volume={830},
  number={2},
  pages={85},
  year={2016},
  publisher={IOP Publishing}
}

@article{route2012arecibo,
  title={The arecibo detection of the coolest radio-flaring brown dwarf},
  author={Route, Matthew and Wolszczan, Aleksander},
  journal={The Astrophysical Journal Letters},
  volume={747},
  number={2},
  pages={L22},
  year={2012},
  publisher={IOP Publishing}
}

@article{burgasser2015radio,
  title={Radio emission and orbital motion from the close-encounter star--brown dwarf binary WISE J072003. 20--084651.2},
  author={Burgasser, Adam J and Melis, Carl and Todd, Jacob and Gelino, Christopher R and Hallinan, Gregg and Gagliuffi, Daniella Bardalez},
  journal={The Astronomical Journal},
  volume={150},
  number={6},
  pages={180},
  year={2015},
  publisher={IOP Publishing}
}

@article{hallinan2008confirmation,
  title={Confirmation of the electron cyclotron maser instability as the dominant source of radio emission from very low mass stars and brown dwarfs},
  author={Hallinan, G and Antonova, A and Doyle, JG and Bourke, S and Lane, C and Golden, A},
  journal={The Astrophysical Journal},
  volume={684},
  number={1},
  pages={644},
  year={2008},
  publisher={IOP Publishing}
}

@ARTICLE{chabrier1997structure,
       author = {{Chabrier}, Gilles and {Baraffe}, Isabelle},
        title = "{Structure and evolution of low-mass stars}",
      journal = {\aap},
         year = 1997,
        month = nov,
       volume = {327},
        pages = {1039-1053},
          doi = {10.48550/arXiv.astro-ph/9704118},
archivePrefix = {arXiv},
       eprint = {astro-ph/9704118},
 primaryClass = {astro-ph},
       adsurl = {https://scixplorer.org/abs/1997A&A...327.1039C}
}

@article{berger2009periodic,
  title={Periodic radio and H$\alpha$ emission from the L dwarf binary 2MASSW J0746425+ 200032: Exploring the magnetic field topology and radius of an L dwarf},
  author={Berger, Edo and Rutledge, RE and Phan-Bao, N and Basri, G and Giampapa, MS and Gizis, JE and Liebert, J and Mart{\'\i}n, E and Fleming, TA},
  journal={The Astrophysical Journal},
  volume={695},
  number={1},
  pages={310},
  year={2009},
  publisher={IOP Publishing}
}

@article{williams2015rotation,
  title={The rotation period and magnetic field of the T dwarf 2MASSI J1047539+ 212423 measured from periodic radio bursts},
  author={Williams, Peter Kelsey George and Berger, Edo},
  journal={The Astrophysical Journal},
  volume={808},
  number={2},
  pages={189},
  year={2015},
  publisher={IOP Publishing}
}

@article{pineda2017panchromatic,
  title={A panchromatic view of brown dwarf aurorae},
  author={Pineda, J Sebastian and Hallinan, Gregg and Kao, Melodie M},
  journal={The Astrophysical Journal},
  volume={846},
  number={1},
  pages={75},
  year={2017},
  publisher={IOP Publishing}
}

@article{lynch2016radio,
  title={Radio detections of southern ultracool dwarfs},
  author={Lynch, Christene and Murphy, T and Ravi, V and Hobbs, G and Lo, K and Ward, C},
  journal={Monthly Notices of the Royal Astronomical Society},
  volume={457},
  number={2},
  pages={1224--1232},
  year={2016},
  publisher={Oxford University Press}
  }

@article{treumann2006electron,
  title={The electron--cyclotron maser for astrophysical application},
  author={Treumann, Rudolf A},
  journal={The Astronomy and Astrophysics Review},
  volume={13},
  number={4},
  pages={229--315},
  year={2006},
  publisher={Springer}
}

@article{saur2004plasma,
  title={Plasma interaction of Io with its plasma torus},
  author={Saur, Joachim and Neubauer, Fritz M and Connerney, JEP and Zarka, Philippe and Kivelson, Margaret G},
  journal={Jupiter: The planet, satellites and magnetosphere},
  volume={1},
  pages={537--560},
  year={2004},
  publisher={Cambridge Univ. Press Cambridge, UK}
}

@article{cowley2001origin,
  title={Origin of the main auroral oval in Jupiter's coupled magnetosphere--ionosphere system},
  author={Cowley, SWH and Bunce, EJ},
  journal={Planetary and Space Science},
  volume={49},
  number={10-11},
  pages={1067--1088},
  year={2001},
  publisher={Elsevier}
}

@article{bhardwaj2000auroral,
  title={Auroral emissions of the giant planets},
  author={Bhardwaj, Anil and Gladstone, G Randall},
  journal={Reviews of Geophysics},
  volume={38},
  number={3},
  pages={295--353},
  year={2000},
  publisher={Wiley Online Library}
}

@article{hallinan2015magnetospherically,
  title={Magnetospherically driven optical and radio aurorae at the end of the stellar main sequence},
  author={Hallinan, G and Littlefair, SP and Cotter, G and Bourke, S and Harding, LK and Pineda, JS and Butler, RP and Golden, A and Basri, Gibor and Doyle, JG and others},
  journal={Nature},
  volume={523},
  number={7562},
  pages={568--571},
  year={2015},
  publisher={Nature Publishing Group UK London}
}

@article{harding2013periodic,
  title={Periodic optical variability of radio-detected ultracool dwarfs},
  author={Harding, Leon K and Hallinan, Gregg and Boyle, Richard P and Golden, Aaron and Singh, Navtej and Sheehan, Brendan and Zavala, Robert T and Butler, Ray F},
  journal={The Astrophysical Journal},
  volume={779},
  number={2},
  pages={101},
  year={2013},
  publisher={IOP Publishing}
}

@article{kao2016auroral,
  title={Auroral radio emission from late L and T dwarfs: a new constraint on dynamo theory in the substellar regime},
  author={Kao, Melodie M and Hallinan, Gregg and Pineda, J Sebastian and Escala, Ivanna and Burgasser, Adam and Bourke, Stephen and Stevenson, David},
  journal={The Astrophysical Journal},
  volume={818},
  number={1},
  pages={24},
  year={2016},
  publisher={IOP Publishing}
}

@article{kao2018strongest,
  title={The strongest magnetic fields on the coolest brown dwarfs},
  author={Kao, Melodie M and Hallinan, Gregg and Pineda, J Sebastian and Stevenson, David and Burgasser, Adam},
  journal={The Astrophysical Journal Supplement Series},
  volume={237},
  number={2},
  pages={25},
  year={2018},
  publisher={IOP Publishing}
}

@article{morley2014spectral,
  title={Spectral variability from the patchy atmospheres of T and Y dwarfs},
  author={Morley, Caroline V and Marley, Mark S and Fortney, Jonathan J and Lupu, Roxana},
  journal={The Astrophysical Journal Letters},
  volume={789},
  number={1},
  pages={L14},
  year={2014},
  publisher={IOP Publishing}
}

@article{mccarthy2025jwst,
  title={The JWST weather report from the isolated exoplanet analog SIMP 0136+ 0933: Pressure-dependent variability driven by multiple mechanisms},
  author={McCarthy, Allison M and Vos, Johanna M and Muirhead, Philip S and Biller, Beth A and Morley, Caroline V and Faherty, Jacqueline and Burningham, Ben and Calamari, Emily and Cowan, Nicolas B and Cruz, Kelle L and others},
  journal={The Astrophysical Journal Letters},
  volume={981},
  number={2},
  pages={L22},
  year={2025},
  publisher={IOP Publishing}
}

@article{nasedkin2025jwst,
  author  = {Nasedkin, E. and Schrader, M. and Vos, J. M. and Biller, B. and
             Burningham, B. and Cowan, N. B. and Faherty, J. K. and
             Gonzales, E. and Lam, M. B. and McCarthy, A. M. and
             Muirhead, P. S. and O'Toole, C. and Plummer, M. K. and
             Su{\'a}rez, G. and Tan, X. and Visscher, C. and
             Whiteford, N. and Zhou, Y.},
  title   = {The {JWST} weather report: Retrieving temperature variations,
             auroral heating, and static cloud coverage on {SIMP-0136}},
  journal = {Astronomy \& Astrophysics},
  year    = {2025},
  volume  = {702},
  pages   = {A1},
  doi     = {10.1051/0004-6361/202555370}
}

@article{faherty2024methane,
  title={Methane emission from a cool brown dwarf},
  author={Faherty, Jacqueline K and Burningham, Ben and Gagn{\'e}, Jonathan and Su{\'a}rez, Genaro and Vos, Johanna M and Alejandro Merchan, Sherelyn and Morley, Caroline V and Rowland, Melanie and Lacy, Brianna and Kiman, Rocio and others},
  journal={Nature},
  volume={628},
  number={8008},
  pages={511--514},
  year={2024},
  publisher={Nature Publishing Group UK London}
}

@article{radigan2014independent,
  title={An independent analysis of the brown dwarf atmosphere monitoring (BAM) data: large-amplitude variability is rare outside the L/T transition},
  author={Radigan, Jacqueline},
  journal={The Astrophysical Journal},
  volume={797},
  number={2},
  pages={120},
  year={2014},
  publisher={IOP Publishing}
}

@article{robinson2014temperature,
  title={Temperature fluctuations as a source of brown dwarf variability},
  author={Robinson, Tyler D and Marley, Mark S},
  journal={The Astrophysical Journal},
  volume={785},
  number={2},
  pages={158},
  year={2014},
  publisher={IOP Publishing}
}

@article{biller2024jwst,
  title={The JWST weather report from the nearest brown dwarfs I: multiperiod JWST NIRSpec+ MIRI monitoring of the benchmark binary brown dwarf WISE 1049AB},
  author={Biller, Beth A and Vos, Johanna M and Zhou, Yifan and McCarthy, Allison M and Tan, Xianyu and Crossfield, Ian JM and Whiteford, Niall and Suarez, Genaro and Faherty, Jacqueline and Manjavacas, Elena and others},
  journal={Monthly Notices of the Royal Astronomical Society},
  volume={532},
  number={2},
  pages={2207--2233},
  year={2024},
  publisher={Oxford University Press}
}

@article{burningham2017retrieval,
  title={Retrieval of atmospheric properties of cloudy L dwarfs},
  author={Burningham, Ben and Marley, Mark S and Line, Michael R and Lupu, Roxana and Visscher, Channon and Morley, Caroline V and Saumon, Didier and Freedman, Richard},
  journal={Monthly Notices of the Royal Astronomical Society},
  volume={470},
  number={1},
  pages={1177--1197},
  year={2017},
  publisher={Oxford University Press}
  }

@article{burningham2021cloud,
  title={Cloud busting: enstatite and quartz clouds in the atmosphere of 2M2224-0158},
  author={Burningham, Ben and Faherty, Jacqueline K and Gonzales, Eileen C and Marley, Mark S and Visscher, Channon and Lupu, Roxana and Gaarn, Josefine and Fabienne Bieger, Michelle and Freedman, Richard and Saumon, Didier},
  journal={Monthly Notices of the Royal Astronomical Society},
  volume={506},
  number={2},
  pages={1944--1961},
  year={2021},
  publisher={Oxford University Press}
}

@article{richard2012new,
  title={New section of the HITRAN database: Collision-induced absorption (CIA)},
  author={Richard, Cyril and Gordon, Iouli E and Rothman, Laurence S and Abel, Martin and Frommhold, Lothar and Gustafsson, Magnus and Hartmann, J-M and Hermans, Christian and Lafferty, Walter J and Orton, Glenn S and others},
  journal={Journal of Quantitative Spectroscopy and Radiative Transfer},
  volume={113},
  number={11},
  pages={1276--1285},
  year={2012},
  publisher={Elsevier}
}

@article{bell1987free,
  title={Free-free absorption coefficient of the negative hydrogen ion},
  author={Bell, KL and Berrington, KA},
  journal={Journal of Physics B: Atomic and Molecular Physics},
  volume={20},
  number={4},
  pages={801},
  year={1987},
  publisher={IOP Publishing}
}

@article{john1988continuous,
  title={Continuous absorption by the negative hydrogen ion reconsidered},
  author={John, TL},
  journal={Astronomy and Astrophysics (ISSN 0004-6361), vol. 193, no. 1-2, March 1988, p. 189-192.},
  volume={193},
  pages={189--192},
  year={1988}
}

@article{rowland2023toward,
  title={Toward robust atmospheric retrieval on cloudy L dwarfs: the impact of thermal and abundance profile assumptions},
  author={Rowland, Melanie J and Morley, Caroline V and Line, Michael R},
  journal={The Astrophysical Journal},
  volume={947},
  number={1},
  pages={6},
  year={2023},
  publisher={IOP Publishing}
}

@article{changeat2019toward,
  title={Toward a more complex description of chemical profiles in exoplanet retrievals: A two-layer parameterization},
  author={Changeat, Quentin and Edwards, Billy and Waldmann, IP and Tinetti, Giovanna},
  journal={The Astrophysical Journal},
  volume={886},
  number={1},
  pages={39},
  year={2019},
  publisher={American Astronomical Society}
}

@article{bourrier2020optical,
  title={Optical phase curve of the ultra-hot Jupiter WASP-121b},
  author={Bourrier, V and Kitzmann, D and Kuntzer, T and Nascimbeni, V and Lendl, M and Lavie, B and Hoeijmakers, HJ and Pino, Lorenzo and Ehrenreich, D and Heng, K and others},
  journal={Astronomy \& Astrophysics},
  volume={637},
  pages={A36},
  year={2020},
  publisher={EDP Sciences}
}

@article{kuhnle2025water,
  title={Water depletion and 15NH3 in the atmosphere of the coldest brown dwarf observed with JWST/MIRI},
  author={K{\"u}hnle, H and Patapis, P and Molli{\`e}re, P and Tremblin, P and Matthews, E and Glauser, AM and Whiteford, N and Vasist, M and Absil, Olivier and Barrado, D and others},
  journal={Astronomy \& Astrophysics},
  volume={695},
  pages={A224},
  year={2025},
  publisher={EDP Sciences}
}

@article{marley2021sonora,
  title={The Sonora brown dwarf atmosphere and evolution models. I. Model description and application to cloudless atmospheres in rainout chemical equilibrium},
  author={Marley, Mark S and Saumon, Didier and Visscher, Channon and Lupu, Roxana and Freedman, Richard and Morley, Caroline and Fortney, Jonathan J and Seay, Christopher and Smith, Adam JRW and Teal, DJ and others},
  journal={The Astrophysical Journal},
  volume={920},
  number={2},
  pages={85},
  year={2021},
  publisher={IOP Publishing}
}

@article{line2015uniform,
  title={Uniform atmospheric retrieval analysis of ultracool dwarfs. I. Characterizing benchmarks, Gl 570D and HD 3651B},
  author={Line, Michael R and Teske, Johanna and Burningham, Ben and Fortney, Jonathan J and Marley, Mark S},
  journal={The Astrophysical Journal},
  volume={807},
  number={2},
  pages={183},
  year={2015},
  publisher={IOP Publishing}
}

@article{foreman2013emcee,
  title={emcee: the MCMC hammer},
  author={Foreman-Mackey, Daniel and Hogg, David W and Lang, Dustin and Goodman, Jonathan},
  journal={Publications of the Astronomical Society of the Pacific},
  volume={125},
  number={925},
  pages={306},
  year={2013},
  publisher={IOP Publishing}
}

@article{asplund2009chemical,
  title={The chemical composition of the Sun},
  author={Asplund, Martin and Grevesse, Nicolas and Sauval, A Jacques and Scott, Pat},
  journal={Annual review of astronomy and astrophysics},
  volume={47},
  number={2009},
  pages={481--522},
  year={2009},
  publisher={Annual Reviews}
}

@article{schwarz1978estimating,
  title={Estimating the dimension of a model},
  author={Schwarz, Gideon},
  journal={The annals of statistics},
  pages={461--464},
  year={1978},
  publisher={JSTOR}
}

@article{helling2008comparison,
  title={A comparison of chemistry and dust cloud formation in ultracool dwarf model atmospheres},
  author={Helling, Ch and Ackerman, A and Allard, France and Dehn, M and Hauschildt, P and Homeier, Derek and Lodders, K and Marley, M and Rietmeijer, F and Tsuji, T and others},
  journal={Monthly Notices of the Royal Astronomical Society},
  volume={391},
  number={4},
  pages={1854--1873},
  year={2008},
  publisher={Blackwell Publishing Ltd Oxford, UK}
}

@article{saumon2007physical,
  title={Physical parameters of two very cool T dwarfs},
  author={Saumon, Didier and Marley, MS and Leggett, SK and Geballe, TR and Stephens, D and Golimowski, DA and Cushing, MC and Fan, X and Rayner, JT and Lodders, K and others},
  journal={The Astrophysical Journal},
  volume={656},
  number={2},
  pages={1136},
  year={2007},
  publisher={IOP Publishing}
}

@article{lodders2002atmospheric,
  title={Atmospheric chemistry in giant planets, brown dwarfs, and low-mass dwarf stars: I. Carbon, nitrogen, and oxygen},
  author={Lodders, Katharina and Fegley Jr, Bruce},
  journal={Icarus},
  volume={155},
  number={2},
  pages={393--424},
  year={2002},
  publisher={Elsevier}
}

@article{reiners2009volume,
  title={A volume-limited sample of 63 m7--m9. 5 dwarfs. i. space motion, kinematic age, and lithium},
  author={Reiners, Ansgar and Basri, Gibor},
  journal={The Astrophysical Journal},
  volume={705},
  number={2},
  pages={1416},
  year={2009},
  publisher={IOP Publishing}
}

@article{fossati2020data,
  title={A data-driven approach to constraining the atmospheric temperature structure of the ultra-hot Jupiter KELT-9b},
  author={Fossati, L and Shulyak, Denis and Sreejith, AG and Koskinen, Tommi and Young, ME and Cubillos, PE and Lara, Luisa Mar{\'\i}a and France, K and Rengel, Miriam and Cauley, PW and others},
  journal={Astronomy \& Astrophysics},
  volume={643},
  pages={A131},
  year={2020},
  publisher={EDP Sciences}
}

@article{fossati2021non,
  title={Non-local thermodynamic equilibrium effects determine the upper atmospheric temperature structure of the ultra-hot Jupiter KELT-9b},
  author={Fossati, L and Young, ME and Shulyak, Denis and Koskinen, T and Huang, C and Cubillos, PE and France, K and Sreejith, AG},
  journal={Astronomy \& Astrophysics},
  volume={653},
  pages={A52},
  year={2021},
  publisher={EDP Sciences}
}

@article{lee2023dynamically,
  title={Dynamically coupled kinetic chemistry in brown dwarf atmospheres--I. Performing global scale kinetic modelling},
  author={Lee, Elspeth KH and Tan, Xianyu and Tsai, Shang-Min},
  journal={Monthly Notices of the Royal Astronomical Society},
  volume={523},
  number={3},
  pages={4477--4491},
  year={2023},
  publisher={Oxford University Press}
}

@article{lee2024dynamically,
  title={Dynamically coupled kinetic chemistry in brown dwarf atmospheres--II. Cloud and chemistry connections in directly imaged sub-Jupiter exoplanets},
  author={Lee, Elspeth KH and Tan, Xianyu and Tsai, Shang-Min},
  journal={Monthly Notices of the Royal Astronomical Society},
  volume={529},
  number={3},
  pages={2686--2701},
  year={2024},
  publisher={Oxford University Press}
}

@article{chen2024global,
  title={Global weather map reveals persistent top-of-atmosphere features on the nearest brown dwarfs},
  author={Chen, Xueqing and Biller, Beth A and Vos, Johanna M and Crossfield, Ian JM and Mace, Gregory N and Hood, Callie E and Tan, Xianyu and Allers, Katelyn N and Martin, Emily C and Bubb, Emma and others},
  journal={Monthly Notices of the Royal Astronomical Society},
  volume={533},
  number={3},
  pages={3114--3143},
  year={2024},
  publisher={Oxford University Press}
}

@article{chen2025jwst,
  title={The JWST weather report from the nearest brown dwarfs II: consistent variability mechanisms over 7 months revealed by 1--14 $\mu$m NIRSpec+ MIRI monitoring of WISE 1049AB},
  author={Chen, Xueqing and Biller, Beth A and Tan, Xianyu and Vos, Johanna M and Zhou, Yifan and Su{\'a}rez, Genaro and McCarthy, Allison M and Morley, Caroline V and Whiteford, Niall and Dupuy, Trent J and others},
  journal={Monthly Notices of the Royal Astronomical Society},
  volume={539},
  number={4},
  pages={3758--3777},
  year={2025},
  publisher={Oxford University Press}
}

@article{ackerman2001precipitating,
  title={Precipitating condensation clouds in substellar atmospheres},
  author={Ackerman, Andrew S and Marley, Mark S},
  journal={The Astrophysical Journal},
  volume={556},
  number={2},
  pages={872--884},
  year={2001}
}

@article{rooney2022new,
  title={A new sedimentation model for greater cloud diversity in giant exoplanets and brown dwarfs},
  author={Rooney, Caoimhe M and Batalha, Natasha E and Gao, Peter and Marley, Mark S},
  journal={The Astrophysical Journal},
  volume={925},
  number={1},
  pages={33},
  year={2022},
  publisher={The American Astronomical Society}
}

@article{batalha2026condensation,
  title={Condensation Clouds in Substellar Atmospheres with Virga},
  author={Batalha, Natasha E and Rooney, Caoimhe M and Visscher, Channon and Moran, Sarah E and Marley, Mark S and Sengupta, Aditya R and Kiefer, Sven and Lodge, Matt G and Mang, James and Morley, Caroline V and others},
  journal={The Astronomical Journal},
  volume={171},
  number={2},
  pages={98},
  year={2026},
  publisher={The American Astronomical Society}
}

@article{lane2007rotational,
  title={Rotational modulation of M/L dwarfs due to magnetic spots},
  author={Lane, C and Hallinan, G and Zavala, RT and Butler, RF and Boyle, RP and Bourke, S and Antonova, A and Doyle, JG and Vrba, FJ and Golden, A},
  journal={The Astrophysical Journal Letters},
  volume={668},
  number={2},
  pages={L163--L166},
  year={2007}
}

@article{schmidt2015boss,
  title={BOSS ultracool dwarfs. I. Colors and magnetic activity of M and L dwarfs},
  author={Schmidt, Sarah J and Hawley, Suzanne L and West, Andrew A and Bochanski, John J and Davenport, James RA and Ge, Jian and Schneider, Donald P},
  journal={The Astronomical Journal},
  volume={149},
  number={5},
  pages={158},
  year={2015},
  publisher={The American Astronomical Society}
}

@article{croll2016long,
  title={Long-term, Multiwavelength Light Curves of Ultra-cool Dwarfs: I. An Interplay of Starspots \& Clouds Likely Drive the Variability of the L3. 5 dwarf 2MASS 0036+ 18},
  author={Croll, Bryce and Muirhead, Philip S and Han, Eunkyu and Dalba, Paul A and Radigan, Jacqueline and Morley, Caroline V and Lazarevic, Marko and Taylor, Brian},
  journal={arXiv preprint arXiv:1609.03586},
  year={2016}
}

@article{richey2020correlation,
  title={On the correlation between L dwarf optical and infrared variability and radio aurorae},
  author={Richey-Yowell, Tyler and Kao, Melodie M and Pineda, J Sebastian and Shkolnik, Evgenya L and Hallinan, Gregg},
  journal={The Astrophysical Journal},
  volume={903},
  number={1},
  pages={74},
  year={2020},
  publisher={The American Astronomical Society}
}

@article{wang2026tempawral,
  title={Tempawral: a time-resolved retrieval framework for variable brown dwarfs and exoplanets},
  author={Wang, Fei and Burningham, Ben and Littlefair, Stuart and Artigau, Etienne and Fujii, Yuka and Faherty, Jacqueline K and Vos, Johanna M},
  journal={Monthly Notices of the Royal Astronomical Society},
  volume={547},
  number={4},
  pages={stag392},
  year={2026},
  publisher={Oxford University Press}
}

@article{allard1997model,
  title={Model atmospheres of very low mass stars and brown dwarfs},
  author={Allard, France and Hauschildt, Peter H and Alexander, David R and Starrfield, Sumner},
  journal={Annual Review of Astronomy and Astrophysics},
  volume={35},
  number={1},
  pages={137--177},
  year={1997},
  publisher={Annual Reviews 4139 El Camino Way, PO Box 10139, Palo Alto, CA 94303-0139, USA}
}

@article{sinclair2017jupiter,
  title={Jupiter’s auroral-related stratospheric heating and chemistry I: analysis of Voyager-IRIS and Cassini-CIRS spectra},
  author={Sinclair, JA and Orton, GS and Greathouse, TK and Fletcher, LN and Moses, JI and Hue, V and Irwin, PGJ},
  journal={Icarus},
  volume={292},
  pages={182--207},
  year={2017},
  publisher={Elsevier}
}

@article{sinclair2018jupiter,
  title={Jupiter’s auroral-related stratospheric heating and chemistry II: analysis of IRTF-TEXES spectra measured in December 2014},
  author={Sinclair, JA and Orton, GS and Greathouse, TK and Fletcher, Leigh N and Moses, JI and Hue, V and Irwin, PGJ},
  journal={Icarus},
  volume={300},
  pages={305--326},
  year={2018},
  publisher={Elsevier}
}

@article{rodriguez2024temperature,
  title={Temperature and composition disturbances in the southern auroral region of Jupiter revealed by JWST/MIRI},
  author={Rodr{\'\i}guez-Ovalle, Pablo and Fouchet, Thierry and Guerlet, Sandrine and Cavali{\'e}, Thibault and Hue, Vincent and L{\'o}pez-Puertas, Manuel and Lellouch, Emmanuel and Sinclair, James A and de Pater, Imke and Fletcher, Leigh N and others},
  journal={Journal of Geophysical Research: Planets},
  volume={129},
  number={6},
  pages={e2024JE008299},
  year={2024},
  publisher={Wiley Online Library}
}

@article{badman2015auroral,
  title={Auroral processes at the giant planets: Energy deposition, emission mechanisms, morphology and spectra},
  author={Badman, Sarah V and Branduardi-Raymont, Graziella and Galand, Marina and Hess, S{\'e}bastien LG and Krupp, Norbert and Lamy, Laurent and Melin, Henrik and Tao, Chihiro},
  journal={Space Science Reviews},
  volume={187},
  number={1},
  pages={99--179},
  year={2015},
  publisher={Springer}
}

@inproceedings{maillard2011molecular,
  title={The molecular ion H3+ in emission in planetary atmospheres},
  author={Maillard, J and Miller, S},
  booktitle={Molecules in the Atmospheres of Extrasolar Planets},
  volume={450},
  pages={19},
  year={2011}
}

@article{tan2019atmospheric,
  title={Atmospheric variability driven by radiative cloud feedback in brown dwarfs and directly imaged extrasolar giant planets},
  author={Tan, Xianyu and Showman, Adam P},
  journal={The Astrophysical Journal},
  volume={874},
  number={2},
  pages={111},
  year={2019},
  publisher={The American Astronomical Society}
}

@article{tan2021atmospheric_a,
  title={Atmospheric circulation of brown dwarfs and directly imaged exoplanets driven by cloud radiative feedback: global and equatorial dynamics},
  author={Tan, Xianyu and Showman, Adam P},
  journal={Monthly Notices of the Royal Astronomical Society},
  volume={502},
  number={2},
  pages={2198--2219},
  year={2021},
  publisher={Oxford University Press}
}

@article{tan2021atmospheric_b,
  title={Atmospheric circulation of brown dwarfs and directly imaged exoplanets driven by cloud radiative feedback: effects of rotation},
  author={Tan, Xianyu and Showman, Adam P},
  journal={Monthly Notices of the Royal Astronomical Society},
  volume={502},
  number={1},
  pages={678--699},
  year={2021},
  publisher={Oxford University Press}
}

@article{iyer2026sphinx,
  title={The SPHINX M Dwarf Spectral Grid. II. New Model Atmospheres and Spectra to Derive the Fundamental Properties of Mid-to-late Type M Dwarfs},
  author={Iyer, Aishwarya R and Line, Michael R and Muirhead, Philip S and Fortney, Jonathan J and Faherty, Jacqueline K},
  journal={The Astrophysical Journal},
  volume={998},
  number={1},
  pages={88},
  year={2026},
  publisher={The American Astronomical Society}
}

@article{rose2023periodic,
  title={Periodic Radio Emission from the T8 Dwarf WISE J062309. 94--045624.6},
  author={Rose, Kovi and Pritchard, Joshua and Murphy, Tara and Caleb, Manisha and Dobie, Dougal and Driessen, Laura and Duchesne, Stefan W and Kaplan, David L and Lenc, Emil and Wang, Ziteng},
  journal={The Astrophysical Journal Letters},
  volume={951},
  number={2},
  pages={L43},
  year={2023},
  publisher={The American Astronomical Society}
}

@article{yiu2025unusual,
  title={Unusual periodic modulation in the radio emission of the methane dwarf binary WISEP J101905. 63+ 652954.2},
  author={Yiu, Timothy WH and Vedantham, Harish K and Callingham, Joseph R and Shimwell, Timothy W},
  journal={Astronomy \& Astrophysics},
  volume={704},
  pages={A281},
  year={2025},
  publisher={EDP Sciences}
}

@article{wandia2026radio,
  title={Radio Activity from the Rapidly Rotating T dwarf 2MASS 2228-4310},
  author={Wandia, Kelvin and Garrett, Michael A and Golden, Aaron and Hallinan, Gregg and Williams-Baldwin, David and Lucatelli, Geferson and Beswick, Robert J and Radcliffe, Jack F and Siemion, Andrew and Myburgh, Talon},
  journal={Monthly Notices of the Royal Astronomical Society},
  pages={stag085},
  year={2026},
  publisher={Oxford University Press}
}

@article{kao2024occurrence,
  title={The occurrence rate of quiescent radio emission for ultracool dwarfs using a generalized semi-analytical Bayesian framework},
  author={Kao, Melodie M and Shkolnik, Evgenya L},
  journal={Monthly Notices of the Royal Astronomical Society},
  volume={527},
  number={3},
  pages={6835--6866},
  year={2024},
  publisher={Oxford University Press}
}

@article{pike2026jwst,
  title={JWST/NIRISS-SOSS Spectroscopic Variability and Auroral Modelling of Warm Ultracool Dwarf LSR J1835+ 3259},
  author={Pike, Eleanor and Littlefair, Stuart and Pineda, J Sebastian and Kao, Melodie and Wang, Fei and Burningham, Ben and Garc{\'\i}a-{\'A}lvarez, David and Hallinan, Gregg and Morley, Caroline and Gizis, John E and others},
  journal={Monthly Notices of the Royal Astronomical Society},
  pages={stag2197},
  year={2026},
  publisher={Oxford University Press}
}

@article{Freedman2008,
  author  = {Freedman, Richard S. and Marley, Mark S. and Lodders, Katharina},
  title   = {Line and Mean Opacities for Ultracool Dwarfs and Extrasolar Planets},
  journal = {The Astrophysical Journal Supplement Series},
  year    = {2008},
  volume  = {174},
  pages   = {504--513},
  doi     = {10.1086/521793}
}

@article{Freedman2014,
  author  = {Freedman, Richard S. and Lustig-Yaeger, Jacob and Fortney, Jonathan J.
             and Lupu, Roxana E. and Marley, Mark S. and Lodders, Katharina},
  title   = {Gaseous Mean Opacities for Giant Planet and Ultracool Dwarf
             Atmospheres over a Range of Metallicities and Temperatures},
  journal = {The Astrophysical Journal Supplement Series},
  year    = {2014},
  volume  = {214},
  pages   = {25},
  doi     = {10.1088/0067-0049/214/2/25}
}

@article{polyansky2018exomol,
  title={ExoMol molecular line lists XXX: a complete high-accuracy line list for water},
  author={Polyansky, Oleg L and Kyuberis, Aleksandra A and Zobov, Nikolai F and Tennyson, Jonathan and Yurchenko, Sergei N and Lodi, Lorenzo},
  journal={Monthly Notices of the Royal Astronomical Society},
  volume={480},
  number={2},
  pages={2597--2608},
  year={2018},
  publisher={Oxford University Press}
}

@article{bell1980free,
  title={The free-free absorption coefficient of the negative pion of molecular hydrogen},
  author={Bell, KL},
  journal={Journal of Physics B: Atomic and Molecular Physics},
  volume={13},
  number={9},
  pages={1859--1865},
  year={1980}
}

@techreport{mcbride1996computer,
  author      = {McBride, Bonnie J. and Gordon, Sanford},
  title       = {Computer Program for Calculation of Complex
                 Chemical Equilibrium Compositions and Applications.
                 {II}. Users Manual and Program Description},
  institution = {NASA Lewis Research Center},
  type        = {NASA Reference Publication},
  number      = {1311},
  year        = {1996},
  address     = {Cleveland, Ohio}
}

@article{Goorvitch1994,
  author  = {Goorvitch, D.},
  title   = {Infrared {CO} Line List for the {$X\,{}^1\Sigma^+$} State},
  journal = {The Astrophysical Journal Supplement Series},
  year    = {1994},
  volume  = {95},
  pages   = {535--552},
  doi     = {10.1086/192110}
}

@article{Schwenke1998,
  author  = {Schwenke, David W.},
  title   = {Opacity of {TiO} from a Coupled Electronic State Calculation
             Parametrized by Ab Initio and Experimental Data},
  journal = {Faraday Discussions},
  year    = {1998},
  volume  = {109},
  pages   = {321--334},
  doi     = {10.1039/A800070K}
}

@misc{Plez1998,
  author = {Plez, B.},
  title  = {{VO} Line List},
  year   = {1998},
  note   = {Private communication, as documented by Freedman et al. (2008)}
}

@article{Burrows2002,
  author  = {Burrows, Adam and Ram, R. S. and Bernath, Peter
             and Sharp, C. M. and Milsom, J. A.},
  title   = {New {CrH} Opacities for the Study of {L} and Brown Dwarf Atmospheres},
  journal = {The Astrophysical Journal},
  year    = {2002},
  volume  = {577},
  pages   = {986--992},
  url     = {https://arxiv.org/abs/astro-ph/0206159}
}

@article{Dulick2003,
  author  = {Dulick, M. and Bauschlicher, Jr., C. W. and Burrows, Adam
             and Sharp, C. M. and Ram, R. S. and Bernath, Peter},
  title   = {Line Intensities and Molecular Opacities of the
             {FeH} {$F^4\Delta_i-X^4\Delta_i$} Transition},
  journal = {The Astrophysical Journal},
  year    = {2003},
  volume  = {594},
  pages   = {651--663},
  url     = {https://arxiv.org/abs/astro-ph/0305162}
}

@article{Allard2007a,
  author  = {Allard, N. F. and Kielkopf, J. F. and Allard, F.},
  title   = {Impact Broadening of Alkali Lines in Brown Dwarfs},
  journal = {The European Physical Journal D},
  year    = {2007},
  volume  = {44},
  pages   = {507--514},
  doi     = {10.1140/epjd/e2007-00230-6}
}

@article{Allard2007b,
  author  = {Allard, N. F. and Spiegelman, F. and Kielkopf, J. F.},
  title   = {Study of the {K--H$_2$} Quasi-Molecular Line Satellite
             in the Potassium Resonance Line},
  journal = {Astronomy \& Astrophysics},
  year    = {2007},
  volume  = {465},
  pages   = {1085--1091}
}

@article{Ryabchikova2015,
  author  = {Ryabchikova, T. and Piskunov, N. and Kurucz, R. L.
             and Stempels, H. C. and Heiter, U. and Pakhomov, Yu.
             and Barklem, P. S.},
  title   = {A Major Upgrade of the {VALD} Database},
  journal = {Physica Scripta},
  year    = {2015},
  volume  = {90},
  number  = {5},
  pages   = {054005},
  doi     = {10.1088/0031-8949/90/5/054005}
}

@article{sharp2007atomic,
  title={Atomic and molecular opacities for brown dwarf and giant planet atmospheres},
  author={Sharp, Christopher M and Burrows, Adam},
  journal={The Astrophysical Journal Supplement Series},
  volume={168},
  number={1},
  pages={140--166},
  year={2007}
}

@article{gharib2021exoplines,
  title={EXOPLINES: molecular absorption cross-section database for brown dwarf and giant exoplanet atmospheres},
  author={Gharib-Nezhad, Ehsan and Iyer, Aishwarya R and Line, Michael R and Freedman, Richard S and Marley, Mark S and Batalha, Natasha E},
  journal={The Astrophysical Journal Supplement Series},
  volume={254},
  number={2},
  pages={34},
  year={2021},
  publisher={The American Astronomical Society}
}

@article{hargreaves2010high,
  title={High-resolution 1.6 $\mu$m Spectra of FeH in M and L Dwarfs},
  author={Hargreaves, Robert J and Hinkle, Kenneth H and Bauschlicher Jr, Charles W and Wende, Sebastian and Seifahrt, Andreas and Bernath, Peter F},
  journal={The Astronomical Journal},
  volume={140},
  number={4},
  pages={919--924},
  year={2010},
  publisher={The American Astronomical Society}
}

@article{shulyak2020stellar,
  title={Stellar impact on disequilibrium chemistry and observed spectra of hot Jupiter atmospheres},
  author={Shulyak, Denis and Lara, Luisa Mar{\'\i}a and Rengel, Miriam and N{\`e}mec, N-E},
  journal={Astronomy \& Astrophysics},
  volume={639},
  pages={A48},
  year={2020},
  publisher={EDP Sciences}
}

@article{lothringer2018extremely,
  title={Extremely irradiated hot Jupiters: non-oxide inversions, H- opacity, and thermal dissociation of molecules},
  author={Lothringer, Joshua D and Barman, Travis and Koskinen, Tommi},
  journal={The Astrophysical Journal},
  volume={866},
  number={1},
  pages={27},
  year={2018},
  publisher={The American Astronomical Society}
}

@article{molliere2020retrieving,
  title={Retrieving scattering clouds and disequilibrium chemistry in the atmosphere of HR 8799e},
  author={Molli{\`e}re, Paul and Stolker, Tomas and Lacour, S and Otten, GPPL and Shangguan, J and Charnay, B and Molyarova, T and Nowak, M and Henning, Th and Marleau, G-D and others},
  journal={Astronomy \& Astrophysics},
  volume={640},
  pages={A131},
  year={2020},
  publisher={EDP Sciences}
}

@article{cushing2005infrared,
  title={An infrared spectroscopic sequence of M, L, and T dwarfs},
  author={Cushing, Michael C and Rayner, John T and Vacca, William D},
  journal={The Astrophysical Journal},
  volume={623},
  number={2},
  pages={1115--1140},
  year={2005}
}

@article{alderson2022comprehensive,
  title={A comprehensive analysis of WASP-17b’s transmission spectrum from space-based observations},
  author={Alderson, L and Wakeford, HR and MacDonald, RJ and Lewis, NK and May, EM and Grant, D and Sing, DK and Stevenson, KB and Fowler, J and Goyal, J and others},
  journal={Monthly Notices of the Royal Astronomical Society},
  volume={512},
  number={3},
  pages={4185--4209},
  year={2022},
  publisher={Oxford University Press}
}

@article{louie2025jwst,
  title={JWST-TST DREAMS: A Precise Water Abundance for Hot Jupiter WASP-17b from the NIRISS SOSS Transmission Spectrum},
  author={Louie, Dana R and Mullens, Elijah and Alderson, Lili and Glidden, Ana and Lewis, Nikole K and Wakeford, Hannah R and Batalha, Natasha E and Col{\'o}n, Knicole D and Gressier, Am{\'e}lie and Long, Douglas and others},
  journal={The Astronomical Journal},
  volume={169},
  number={2},
  pages={86},
  year={2025},
  publisher={The American Astronomical Society}
}

@article{zuckerman2026can,
  title={Can Auroral Heating Explain Brown Dwarf Thermal Inversions?},
  author={Zuckerman, Anna and Mang, James and Pineda, J Sebastian and Morley, Caroline V and Brain, David},
  journal={The Astrophysical Journal},
  volume={1010},
  number={2},
  pages={222},
  year={2026},
  publisher={The American Astronomical Society}
}

@article{souto2020stellar,
  title={Stellar characterization of M dwarfs from the APOGEE survey: a calibrator sample for M-dwarf metallicities},
  author={Souto, Diogo and Cunha, Katia and Smith, Verne V and Allende Prieto, C and Burgasser, Adam and Covey, Kevin and Garcia-Hernandez, DA and Holtzman, Jon A and Johnson, Jennifer A and J{\"o}nsson, Henrik and others},
  journal={The Astrophysical Journal},
  volume={890},
  number={2},
  pages={133},
  year={2020},
  publisher={The American Astronomical Society}
}

@article{souto2022detailed,
  title={Detailed Chemical Abundances for a Benchmark Sample of M Dwarfs from the APOGEE Survey},
  author={Souto, Diogo and Cunha, Katia and Smith, Verne V and Prieto, C Allende and Covey, Kevin and Garcia-Hernandez, DA and Holtzman, Jon A and J{\"o}nsson, Henrik and Mahadevan, Suvrath and Majewski, Steven R and others},
  journal={The Astrophysical Journal},
  volume={927},
  number={1},
  pages={123},
  year={2022},
  publisher={The American Astronomical Society}
}

@article{hejazi2024high,
  title={High-resolution Elemental Abundance Measurements of Cool JWST Planet Hosts Using AutoSpecFit: An Application to the Sub-Neptune K2-18b’s Host M Dwarf},
  author={Hejazi, Neda and Crossfield, Ian JM and Souto, Diogo and Brande, Jonathan and Nordlander, Thomas and Marfil, Emilio and Cunha, Katia and Coria, David R and Maas, Zachary G and Polanski, Alex S and others},
  journal={The Astrophysical Journal},
  volume={973},
  number={1},
  pages={31},
  year={2024},
  publisher={The American Astronomical Society}
}

@article{smith2026understanding,
  title={Understanding the Energy Input Required for Methane Emission on CWISEP J193518. 59-154620.3: A Comprehensive Analysis},
  author={Smith, Kayla J and Marley, Mark S and Koskinen, Tommi T and Mang, James},
  journal={The Astrophysical Journal},
  volume={1009},
  number={2},
  pages={192},
  year={2026},
  publisher={The American Astronomical Society}
}

@ARTICLE{malcolm2026eso,
       author = {{Malcolm}, C.~R. and {Grasser}, N. and {Snellen}, I.~A.~G. and {de Regt}, S. and {Gonz{\'a}lez Picos}, D. and {Zhang}, Y. and {Stolker}, T. and {Gandhi}, S. and {Molli{\`e}re}, P. and {Nasedkin}, E. and et al.},
        title = "{The ESO SupJup Survey XI. Atmospheric properties of six isolated M- and L-type dwarfs with CRIRES+}",
      journal = {arXiv e-prints},
         year = 2026,
        month = jun,
          eid = {arXiv:2606.27107},
        pages = {arXiv:2606.27107},
          doi = {10.48550/arXiv.2606.27107},
archivePrefix = {arXiv},
       eprint = {2606.27107},
 primaryClass = {astro-ph.EP},
       adsurl = {https://scixplorer.org/abs/2026arXiv260627107M}
}

@article{mamonova2026young,
  title={Young M-dwarfs flare activity model: Towards better exoplanetary atmospheric characterisation},
  author={Mamonova, E and Kowalski, AF and Herbst, K and Wedemeyer, S and Werner, SC},
  journal={Astronomy \& Astrophysics},
  volume={705},
  pages={A165},
  year={2026},
  publisher={EDP Sciences}
}

@article{narain1996chromospheric,
  title={Chromospheric and coronal heating mechanisms II},
  author={Narain, U and Ulmschneider, P},
  journal={Space Science Reviews},
  volume={75},
  number={3},
  pages={453--509},
  year={1996},
  publisher={Springer}
}

@article{klimchuk2006solving,
  title={On solving the coronal heating problem},
  author={Klimchuk, James A},
  journal={Solar Physics},
  volume={234},
  number={1},
  pages={41--77},
  year={2006},
  publisher={Springer}
}

@article{muller2019atmospheric,
  title={Atmospheric waves and their possible effect on the thermal structure of Saturn's thermosphere},
  author={M{\"u}ller-Wodarg, ICF and Koskinen, TT and Moore, L and Serigano, J and Yelle, RV and H{\"o}rst, S and Waite, JH and Mendillo, M},
  journal={Geophysical Research Letters},
  volume={46},
  number={5},
  pages={2372--2380},
  year={2019},
  publisher={Wiley Online Library}
}

@article{muller2025temperatures,
  title={Temperatures of Jupiter’s upper atmosphere: The role of the planetary magnetic field},
  author={M{\"u}ller-Wodarg, Ingo CF and I{\~n}urrigarro, Peio and Moore, Luke and Koskinen, Tommi T and Medvedev, Alexander S},
  journal={The Astrophysical Journal Letters},
  volume={990},
  number={1},
  pages={L22},
  year={2025},
  publisher={The American Astronomical Society}
}

@article{visscher2006atmospheric,
  title={Atmospheric chemistry in giant planets, brown dwarfs, and low-mass dwarf stars. II. Sulfur and phosphorus},
  author={Visscher, Channon and Lodders, Katharina and Fegley, Jr, Bruce},
  journal={The Astrophysical Journal},
  volume={648},
  number={2},
  pages={1181--1195},
  year={2006}
}

@article{visscher2010atmospheric,
  title={Atmospheric chemistry in giant planets, brown dwarfs, and low-mass dwarf stars. III. Iron, magnesium, and silicon},
  author={Visscher, Channon and Lodders, Katharina and Fegley Jr, Bruce},
  journal={The Astrophysical Journal},
  volume={716},
  number={2},
  pages={1060--1075},
  year={2010},
  publisher={The American Astronomical Society}
}

@article{visscher2012chemical,
  title={Chemical timescales in the atmospheres of highly eccentric exoplanets},
  author={Visscher, Channon},
  journal={The Astrophysical Journal},
  volume={757},
  number={1},
  pages={5},
  year={2012},
  publisher={The American Astronomical Society}
}

@article{moses2013compositional,
  title={Compositional diversity in the atmospheres of hot Neptunes, with application to GJ 436b},
  author={Moses, Julianne I and Line, Michael R and Visscher, Channon and Richardson, Molly R and Nettelmann, Nadine and Fortney, Jonathan J and Barman, Travis S and Stevenson, KB and Madhusudhan, N},
  journal={The Astrophysical Journal},
  volume={777},
  number={1},
  pages={34},
  year={2013},
  publisher={The American Astronomical Society}
}

@article{saumon2012new,
  title={New H2 collision-induced absorption and NH3 opacity and the spectra of the coolest brown dwarfs},
  author={Saumon, Didier and Marley, Mark S and Abel, Martin and Frommhold, Lothar and Freedman, Richard S},
  journal={The Astrophysical Journal},
  volume={750},
  number={1},
  pages={74},
  year={2012},
  publisher={The American Astronomical Society}
}




\appendix


\section{Sensitivity of Model Spectra to
\texorpdfstring{H$^{-}$}{H-}, Alkali, and Cloud Parameters}

We investigate the spectral sensitivity to the amplitude, pressure location, and pressure width of the $\mathrm{H}^{-}$ abundance perturbation, the Na and K abundances, and the individual cloud parameters. These tests assess how each parameter affects the emergent spectrum and explore potential degeneracies among $\mathrm{H}^{-}$ absorption, alkali absorption, and cloud opacity. Spectral changes are calculated relative to a reference model with zero $\mathrm{H}^{-}$ abundance enhancement. The temperature--pressure profile and all parameters other than those being varied are held fixed.

\begin{figure*}
    \centering
    \includegraphics[width=1.8\columnwidth]{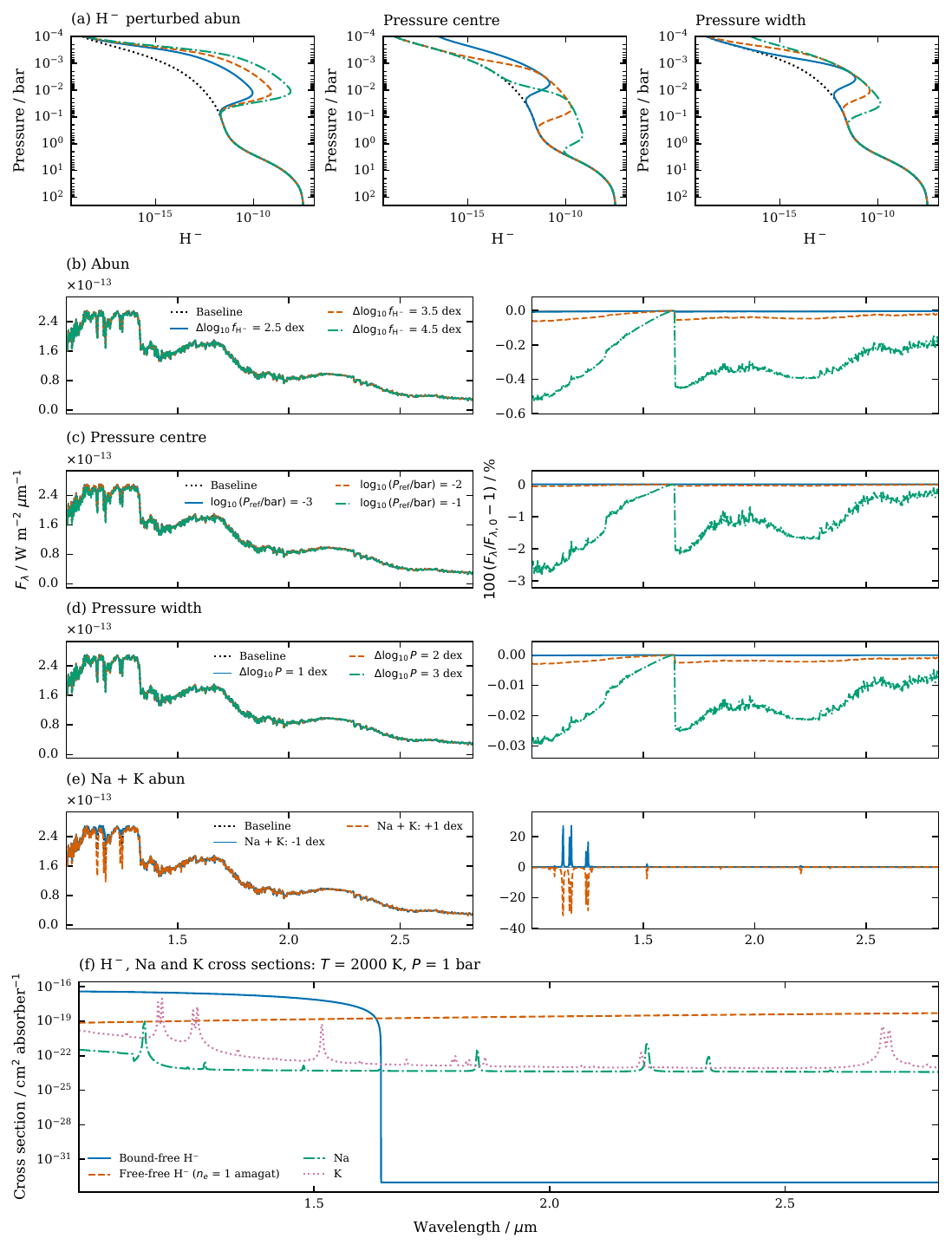}
    \caption{Spectral sensitivity to $\mathrm{H}^{-}$ and alkali abundances at a fixed temperature--pressure profile. The top row shows the $\mathrm{H}^{-}$ abundance profiles obtained by varying the abundance offset, pressure centre, and pressure width of the perturbation. The following four rows show the corresponding spectral responses for these three tests and for a joint Na and K abundance sweep, with emergent spectra on the left and percentage flux changes relative to the reference spectrum on the right. Colours and line styles link each $\mathrm{H}^{-}$ trial to its abundance profile. The reference spectrum has zero $\mathrm{H}^{-}$ abundance offset, whereas the pressure-centre and pressure-width sweeps adopt the retrieved nonzero offset. The bottom panel compares the $\mathrm{H}^{-}$ bound-free, effective free-free, Na, and K cross sections at the indicated temperature and pressure. The effective free-free curve assumes a reference electron density of one amagat.}
    \label{fig:hminus_alkali_sensitivity}
\end{figure*}

\begin{figure*}
    \centering
    \includegraphics[width=\textwidth]{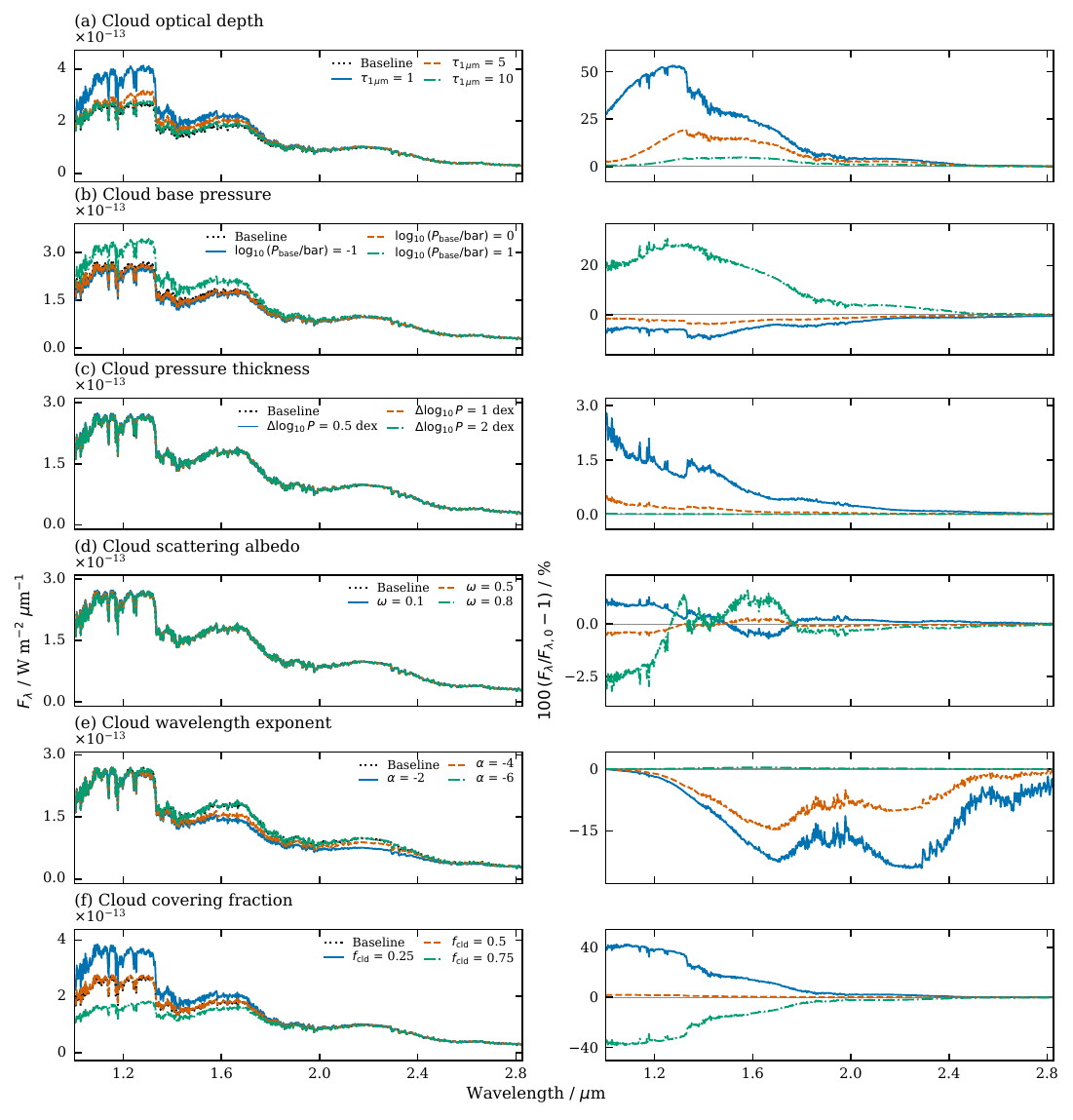}
    \caption{Spectral sensitivity to cloud parameters at a fixed temperature--pressure profile. Each row varies one cloud parameter: optical depth at $1\,\mu{\rm m}$, cloud-base pressure, pressure thickness, single-scattering albedo, wavelength exponent, or covering fraction. Left panels show the emergent spectra, and right panels show percentage flux changes relative to the reference spectrum, which has zero $\mathrm{H}^{-}$ abundance offset. Legends give the absolute trial parameter values, and the dotted black curve in each left panel shows the reference spectrum. All other model parameters remain fixed.}
    \label{fig:cloud_sensitivity}
\end{figure*}

Figure~\ref{fig:hminus_alkali_sensitivity} shows that changes in the $\mathrm{H}^{-}$ abundance enhancement produce a broad spectral response, with a pronounced transition near the bound-free threshold at approximately $1.64\,\mu$m. In contrast, variations in the Na and K abundances primarily affect discrete absorption features at shorter wavelengths. Cloud variations produce broader changes in the continuum level and spectral shape, with distinct wavelength dependence for different cloud parameters (Figure~\ref{fig:cloud_sensitivity}). These differences suggest that the wavelength dependence of the spectral response can help distinguish enhanced $\mathrm{H}^{-}$ bound-free absorption from alkali and cloud effects within the adopted model. However, these sensitivity tests do not by themselves establish how well the effects can be separated when multiple parameters vary simultaneously.

\section{Cloud-Free Atmosphere Test}

\begin{figure}
    \centering
    \includegraphics[width=\columnwidth]{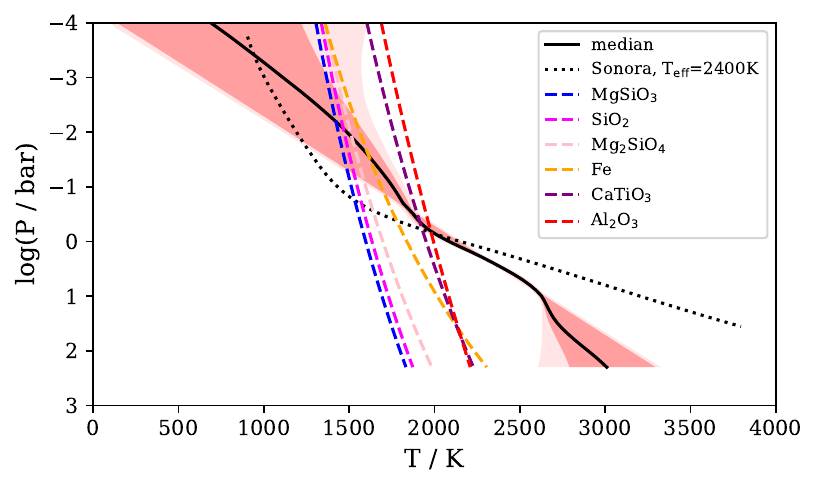}
    \caption{Retrieved temperature--pressure profile for the cloud-free model of LSR~J1835+3259, using a flexible 13-knot spline parameterization.}
    \label{fig_clear_met_zero_PT}
\end{figure}

Given the high effective temperature of LSR~J1835+3259, we also test a cloud-free atmospheric configuration. This model combines a vertically non-uniform FeH abundance, a free metallicity controlling the equilibrium $\mathrm{H}^{-}$ profile, and a flexible temperature--pressure profile represented by a 13-knot spline. The cloud-free model provides the poorest spectral fit among the configurations listed in Table~\ref{tab2}. Figure~\ref{fig_clear_met_zero_PT} shows its retrieved temperature--pressure profile. In the absence of cloud continuum opacity, the profile departs substantially from the adiabatic gradient and bends towards lower temperatures in the deep atmosphere.

\section{\texorpdfstring{Al$_2$O$_3$}{Al2O3} Cloud Test}

\begin{figure*}
    \centering
    \includegraphics[width=\textwidth]{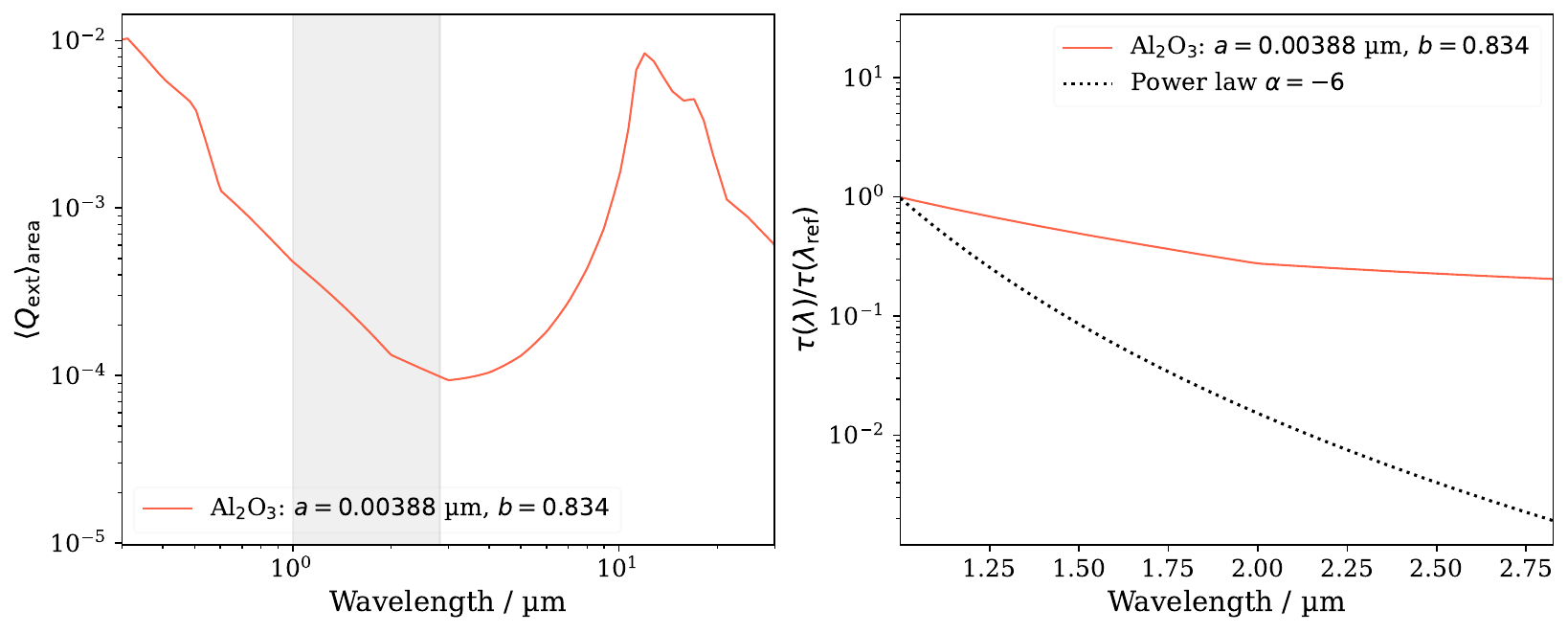}
    \caption{Retrieved $\mathrm{Al_2O_3}$ cloud extinction compared with a power-law prescription. Left: geometric-area-weighted mean extinction efficiency calculated using the maximum-likelihood Hansen particle-size distribution. Grey shading indicates the NIRISS wavelength coverage. Right: the corresponding extinction profile, normalized at the grid wavelength nearest $1\,\mu{\rm m}$, compared with a power law proportional to $\lambda^{-6}$ (black dotted line).}
    \label{fig_al2o3_cloud}
\end{figure*}

In addition to the power-law cloud prescription, we test a cloud model based on $\mathrm{Al_2O_3}$ particles. This condensate is a plausible candidate because its condensation curve intersects the retrieved temperature--pressure profile near the cloud location inferred using the power-law prescription. The $\mathrm{Al_2O_3}$ retrieval yields a wavelength dependence of extinction qualitatively similar to that of the power-law cloud. As shown in Figure~\ref{fig_al2o3_cloud}, the retrieval favours very small particles. The resulting extinction decreases rapidly with wavelength, concentrating the cloud's spectral influence at shorter wavelengths.

However, this model places the cloud base at approximately 10~bar, deeper than inferred using the power-law prescription. At this pressure, the retrieved temperatures are too high for $\mathrm{Al_2O_3}$ to remain stable as a condensate. The inferred cloud location therefore calls into question the physical plausibility of this particular $\mathrm{Al_2O_3}$ cloud solution for LSR~J1835+3259.

\bsp	
\label{lastpage}
\end{document}